\documentclass[pre,twocolumn,superscriptaddress,floatfix]{revtex4-2}
\usepackage{amsmath,amssymb,amsthm}
\usepackage{graphicx}
\usepackage{bm}
\usepackage{xcolor}
\usepackage[colorlinks=true,linkcolor=blue!50!black,citecolor=blue!50!black,urlcolor=blue!50!black]{hyperref}

\begin{document}

\title{Propagation delay in inertial swarmalators with finite-range coupling}

\author{Anirban Ray}
\email{anirban.chaos@gmail.com}
\affiliation{Department of Physics, Gour Mahavidyalaya, Malda, West Bengal, India}

\date{\today}

\begin{abstract}
We study inertial swarmalators with finite-range coupling whose interactions travel at a finite speed $c$, so that every delay $\tau_{ij}=|\mathbf{x}_i-\mathbf{x}_j|/c$ is set by the swarm's geometry and bounded by $r/c$. The state dependence of the delay drops out of the linear stability of stationary states, and neither delay nor inertia can move a steady stability boundary: they act only through Hopf crossings. For the states we study these reduce to a scalar problem that we solve in closed form. In one dimension the async state maps exactly onto this problem, giving a critical signal speed $c_H=r|J|/\pi^2$ in the overdamped symmetric case. In two dimensions the phase sector of the synchronized crystal obeys the delay-independent criterion $2\mu KD_i\le1$ known from damped consensus networks; we show that it marks the onset of resonance of the local phase mode and is sharp. The async disk loses stability through a uniform phase mode that decouples from the positions, with the range-independent threshold $c_H=2|K|/\pi^2$; for a uniform delay the same mode gives $|K_c|\tau=\mathrm{const}$, explaining a reported power law. With a common intrinsic frequency the delay survives as a distance-dependent phase lag that drives a transition to a $120^\circ$ state. Direct simulations, and integrations of the linearized delay equations on relaxed configurations, confirm the predictions.

\end{abstract}

\maketitle

\section{Introduction}

Swarmalators are mobile oscillators whose internal phases and spatial positions are coupled in both directions: phase similarity modulates spatial attraction, and spatial proximity modulates phase coupling~\cite{okeeffe2017}. The minimal model of O'Keeffe, Hong and Strogatz (OHS) already produces a small zoo of collective states, ranging from static async and static sync to phase waves and their active counterparts. Its one-dimensional ring reduction has made several of these states analytically accessible~\cite{okeeffe2022ring,yoon2022}. Two physical ingredients that the original model leaves out have recently attracted attention separately. The first is inertia, which turns the overdamped dynamics into second-order dynamics and, as in the Kuramoto model~\cite{tanaka1997,gupta2014}, is known to change the character of transitions; in the one-dimensional swarmalator model it produces unsteady ``thrashing'' phase waves through a subcritical Hopf bifurcation~\cite{okeeffe2026inertia}, and in two dimensions it has been combined with finite-range coupling~\cite{ray2026}. The second is time delay, which is unavoidable whenever interactions are mediated by signals, chemical messengers or sensing and actuation lags~\cite{blum2022,blum2025aging,lambu2026,okeeffe2026delay,djeudjo2026asym,okeeffe2026freq}. A third ingredient, which matters for the delay because it bounds it, is the range of the interactions. Finite-range coupling has been studied in two dimensions, for the spatial interaction only~\cite{lee2021} and in both channels~\cite{ray2026}, and, analytically, in the one-dimensional model~\cite{sar2025range}; it is the natural setting for robotic swarms whose sensors have a fixed reach~\cite{sar2025range}. See Ref.~\cite{sar2025review} for a recent review.

In all delayed swarmalator models studied so far, the delay is a fixed parameter. It is the same for every pair of interacting units and is set by hand, independently of how far apart they are. In two dimensions it has been restricted to the phase coupling, where it produces breathing transients, boiling and quasi-crystalline states~\cite{blum2022,blum2025aging} and a double explosive transition between synchrony and asynchrony~\cite{lambu2026}. In one dimension it has been placed in all coupling channels~\cite{okeeffe2026delay}, in selected channels~\cite{djeudjo2026asym}, or combined with a common intrinsic frequency~\cite{okeeffe2026freq}. Yet the very mechanism that is usually invoked to motivate delay, the finite speed at which a signal travels from one unit to another, implies a delay that grows with distance. Range-dependent delays of this kind are known to generate new rotational and toroidal states in swarms without internal phases~\cite{schwartz2020} and to complicate flocking in Cucker--Smale models~\cite{haskovec2021}. To our knowledge they have not been studied for swarmalators. Nor has the interplay of delay and inertia, although Smirnov \emph{et al.}~\cite{smirnov2025} have shown, by a multiple-scale reduction that includes a one-dimensional swarmalator example, that weak delay generates an effective inertial term. This raises the question of what delay does to swarmalators that are already inertial.

In this paper we study a two-dimensional swarmalator model that combines the three ingredients that make these questions sharp: inertia in both position and phase, coupling of finite range $r$, and a propagation delay $\tau_{ij}=|\mathbf{x}_i-\mathbf{x}_j|/c$ fixed by a finite signal speed $c$. Finite range plays a structural role here, beyond its usual role of making the interactions local~\cite{lee2021,sar2025range}. Because every interaction is confined to a disk of radius $r$, every delay is bounded by the transit time $T=r/c$. The delay distribution is set by the geometry of the swarm itself, which turns the delay from an external parameter into a property of the configuration.

Our results are of two kinds. The first are general statements about how delay and inertia enter the stability of any stationary collective state. We show that the state dependence of the delay disappears at linear order (Lemma~1) and that delay and inertia cannot move the steady stability boundaries of the overdamped instantaneous model at all (Theorem~1). Everything that delay and inertia do to the stability of stationary states happens through Hopf crossings. For the scalar problem that underlies these crossings, we derive closed-form thresholds for uniform and uniformly distributed delays, and we show that in the strongly inertial limit the onset depends on the delay distribution only through its mean.

The second kind are exact results for the two states in which the model is analytically tractable. For the one-dimensional reduction we derive the characteristic equation of the async state with propagation delay. In the symmetric case it collapses exactly to a scalar problem with a uniformly distributed delay, whose Hopf threshold $c_H$ we obtain in closed form for all inertias. As a limiting case, the same analysis extends to inertial swarmalators the Hopf boundary $\tau_H=2\pi/|J+K|$ that destabilizes the async state of the uniformly delayed model even for purely repulsive couplings~\cite{okeeffe2026delay,okeeffe2026freq}. For the two-dimensional synchronized crystal we show that the phase sector is stable for every delay configuration whenever $2\mu KD_i\le1$. This is the swarmalator form of a delay-independent criterion known for damped consensus networks~\cite{munz2008}. Here it coincides with the absence of a resonance peak in the local phase mode, and we show that it is sharp. For the two-dimensional async disk, which is not tractable in closed form, we show that its delay-induced instability is carried by a uniform phase mode that decouples from the positions. The two-dimensional measure turns the propagation delay into the same uniformly distributed delay as in one dimension. In the overdamped limit this gives the range-independent threshold $c_H=2|K|/\pi^2$. With a uniform delay it gives a hyperbolic boundary $|K_c|\tau=\mathrm{const}$, which accounts for the power law observed by Lambu \emph{et al.}~\cite{lambu2026}. When a common intrinsic frequency is present, the propagation delay cannot be removed by a change of frame. It survives as a distance-dependent Sakaguchi phase lag~\cite{sakaguchi1986,lizarraga2023,senthamizhan2025} that ties the lattice constant and the collective frequency together. The predictions are tested against direct numerical integration of the full state-dependent delay equations and, for the crystal thresholds, against integration of the linearized delay equations on relaxed configurations.

The paper is organized as follows. Section~\ref{sec:model} defines the model and discusses the light-cone delay. Section~\ref{sec:general} develops the general linear theory and the scalar prototype. Section~\ref{sec:1d} treats the one-dimensional reduction and Sec.~\ref{sec:1d_numerics} compares it with simulations. Section~\ref{sec:sync} analyses the synchronized crystal, Sec.~\ref{sec:freq} the effect of a common frequency, Sec.~\ref{sec:async2d} the async disk, and Sec.~\ref{sec:discussion} discusses the results. Technical details are collected in the Appendices.

\section{Model}
\label{sec:model}

\subsection{Equations of motion}

We consider $N$ swarmalators moving in the plane. Swarmalator $i$ carries a position $\mathbf{x}_i\in\mathbb{R}^2$ and an internal phase $\theta_i\in\mathbb{S}^1$. Both degrees of freedom are endowed with inertia and linear damping, interactions are restricted to a disk of radius $r$, and every interaction is mediated by a signal that travels from the emitter to the receiver at a finite speed $c$. The model differs from the inertial finite-range swarmalator model of Ref.~\cite{ray2026}, in which position and phase are driven by the gradient of a single pair potential with a Gaussian kernel and carry a common mass. Here we keep the couplings of the original OHS model~\cite{okeeffe2017}, with a phase-independent attraction, a repulsion $1/d$ and a hard cutoff, and allow different inertias, so that the results can be compared directly with the delayed OHS models of Refs.~\cite{blum2022,lambu2026}. In units in which the damping coefficients and the amplitudes of the spatial attraction and repulsion are equal to unity, the equations of motion read
\begin{align}
m\,\ddot{\mathbf{x}}_i+\dot{\mathbf{x}}_i &= \frac{1}{N_i}\sum_{j\in\mathcal{N}_i}\tilde{\mathbf{e}}_{ij}\Bigl[1+J\cos(\tilde\theta_{j}-\theta_i)-\frac{1}{\tilde d_{ij}}\Bigr], \label{eq:x}\\
\mu\,\ddot{\theta}_i+\dot{\theta}_i &= \omega_i+\frac{K}{N_i}\sum_{j\in\mathcal{N}_i}\frac{\sin(\tilde\theta_{j}-\theta_i)}{\tilde d_{ij}}, \label{eq:th}
\end{align}
where the tilde marks retarded quantities,
\begin{equation}
\tilde{\mathbf{x}}_{ij}=\mathbf{x}_j(t-\tau_{ij})-\mathbf{x}_i(t),\qquad \tilde\theta_j=\theta_j(t-\tau_{ij}),
\label{eq:retarded}
\end{equation}
with $\tilde d_{ij}=|\tilde{\mathbf{x}}_{ij}|$ and $\tilde{\mathbf{e}}_{ij}=\tilde{\mathbf{x}}_{ij}/\tilde d_{ij}$, so that the bracket in Eq.~\eqref{eq:x} combines the phase-modulated attraction with the repulsion $-1/\tilde d_{ij}$. The neighbourhood of $i$ is $\mathcal{N}_i(t)=\{j\neq i:\ |\mathbf{x}_j(t)-\mathbf{x}_i(t)|\le r\}$, and $N_i=|\mathcal{N}_i|$ is its size (the sums are set to zero when $N_i=0$). The receiver always uses its own current state, while the state of the emitter is read off at the emission time $t-\tau_{ij}$. Equations~\eqref{eq:x} and \eqref{eq:th} reduce to the model of O'Keeffe, Hong and Strogatz (OHS)~\cite{okeeffe2017} for $m=\mu=0$, $r\to\infty$, $c\to\infty$, to an inertial swarmalator model with finite-range coupling for $c\to\infty$, and, for $m=\mu=0$ and $r\to\infty$ with the delay restricted to the phase and taken uniform, to the delayed model of Refs.~\cite{blum2022,blum2025aging,lambu2026}.

\subsection{Light-cone delay}

A signal that leaves $j$ at time $t-\tau_{ij}$ and reaches $i$ at time $t$ has travelled the distance between the emitter's position at emission and the receiver's position at reception. The delay is therefore fixed implicitly by the light-cone condition
\begin{equation}
c\,\tau_{ij}=\bigl|\mathbf{x}_i(t)-\mathbf{x}_j(t-\tau_{ij})\bigr|.
\label{eq:lightcone}
\end{equation}
Throughout we use the quasi-static form
\begin{equation}
\tau_{ij}(t)=\frac{|\mathbf{x}_i(t)-\mathbf{x}_j(t)|}{c},
\label{eq:qs}
\end{equation}
and we now bound the error this introduces. Let $V$ be an upper bound for the speeds $|\dot{\mathbf{x}}_j|$ and write $d(s)=|\mathbf{x}_i(t)-\mathbf{x}_j(t-s)|$. By the triangle inequality $|d(s)-d(0)|\le|\mathbf{x}_j(t)-\mathbf{x}_j(t-s)|\le Vs$. If $\tau^{\rm lc}$ solves Eq.~\eqref{eq:lightcone} and $\tau^{\rm qs}=d(0)/c$, then $|\tau^{\rm lc}-\tau^{\rm qs}|=|d(\tau^{\rm lc})-d(0)|/c\le (V/c)\,\tau^{\rm lc}$. The relative error of Eq.~\eqref{eq:qs} is thus at most $V/c$. It vanishes identically for the stationary configurations around which all linear analyses below are carried out, and is small whenever swarmalators move slowly compared with the signal. Because the delay depends on the instantaneous configuration, Eqs.~\eqref{eq:x}--\eqref{eq:qs} form a system of state-dependent delay differential equations~\cite{hartung2006}.

\subsection{Parameters}

The control parameters are the phase--space coupling $J$, the phase coupling $K$, the two inertias $m$ and $\mu$, the interaction range $r$, the signal speed $c$, and the natural frequencies $\omega_i$. Two dimensionless combinations recur below. The first is the transit time across the interaction range in units of the damping time, $T=r/c$, which bounds every delay in the system, $0\le\tau_{ij}\le T$. This bound is a direct consequence of finite-range coupling; in an all-to-all model the delays are unbounded across a growing cluster. The second is the product of the phase inertia with the local phase stiffness, which will turn out to control whether delays can destabilize synchrony at all (Sec.~\ref{sec:sync}). Unless stated otherwise we take $\omega_i=0$, for which a frame rotating with the natural frequency would remove $\omega$ in the instantaneous model. With delay this is no longer possible~\cite{yeung1999,okeeffe2026freq}; the case of a common nonzero frequency is the subject of Sec.~\ref{sec:freq}.

\section{Linear theory about stationary states}
\label{sec:general}

The collective states of the overdamped, instantaneous model that are stationary (static async, static sync, static phase wave~\cite{okeeffe2017}) are equilibria of Eqs.~\eqref{eq:x}--\eqref{eq:th} for any $m$, $\mu$ and $c$, since none of these parameters enters the right-hand sides evaluated on a time-independent configuration. Their stability, however, does depend on $m$, $\mu$ and $c$. This section establishes the general structure of that dependence.

\subsection{Frozen-delay lemma}

Collect all coordinates into $z=(\mathbf{x}_1,\theta_1,\ldots,\mathbf{x}_N,\theta_N)$, let $z^*$ be a stationary configuration with no pair at separation exactly $r$, and write $z(t)=z^*+\varepsilon\zeta(t)$.

\emph{Lemma 1.} To first order in $\varepsilon$, the retarded coordinates are
\begin{equation}
z_j\bigl(t-\tau_{ij}(t)\bigr)=z_j^*+\varepsilon\,\zeta_j(t-\tau_{ij}^*)+O(\varepsilon^2),
\label{eq:lemma}
\end{equation}
with the frozen delays $\tau^*_{ij}=|\mathbf{x}_i^*-\mathbf{x}_j^*|/c$, and the neighbourhoods $\mathcal{N}_i$ are those of $z^*$.

\emph{Proof.} The delay is a smooth function of the configuration away from coincident particles, so $\tau_{ij}(t)=\tau^*_{ij}+\varepsilon\,\delta\tau_{ij}(t)+O(\varepsilon^2)$. Then
\begin{align}
z_j(t-\tau_{ij})&=z_j^*+\varepsilon\,\zeta_j\bigl(t-\tau^*_{ij}-\varepsilon\delta\tau_{ij}\bigr)\nonumber\\
&=z_j^*+\varepsilon\,\zeta_j(t-\tau^*_{ij})-\varepsilon^2\,\delta\tau_{ij}\,\dot\zeta_j(t-\tau^*_{ij})+\ldots,
\end{align}
because the base state does not depend on time. The perturbation of the delay multiplies the time derivative of the base state, which vanishes, so it enters only at second order. For the light-cone prescription~\eqref{eq:lightcone} the delay is defined implicitly. Because the base state is at rest, the emitter speed is zero, far below $c$, and the implicit function theorem gives $\tau_{ij}$ as a smooth function of the perturbation with the same leading term $\tau^*_{ij}$, so the expansion holds unchanged. Finally, since no pair of $z^*$ sits at the cutoff, a sufficiently small perturbation moves no pair across $d=r$, and the neighbourhoods $\mathcal N_i$ and the normalizations $N_i$ are those of $z^*$. $\square$

The state-dependent delay is therefore replaced, at linear order, by a fixed distributed delay set by the geometry of the base configuration. Moreover, the quasi-static and light-cone prescriptions have identical linearizations.

\subsection{Structure of the characteristic equation}

By Lemma~1, the linearization of Eqs.~\eqref{eq:x}--\eqref{eq:th} about $z^*$ takes the form
\begin{equation}
M\ddot\zeta_i+\dot\zeta_i=\sum_{j}B_{ij}\,\zeta_j(t)+\sum_{j\in\mathcal{N}_i}A_{ij}\,\zeta_j(t-\tau^*_{ij}),
\label{eq:linear}
\end{equation}
with $M={\rm diag}(m,m,\mu)$ and $3\times3$ blocks evaluated on the base state: $A_{ij}$ is the derivative of the right-hand side $F_i$ of Eqs.~\eqref{eq:x}--\eqref{eq:th} with respect to the retarded coordinates of partner $j$, and $B_{ij}$ the derivative with respect to current coordinates. For the equations as written, $B_{ij}$ is diagonal ($B_{ij}=B_i\delta_{ij}$), because by Lemma~1 the current partner positions entering $\tau_{ij}$ do not contribute. In the rotating frame of Sec.~\ref{sec:freq}, however, the lag $k|\mathbf{x}_i-\mathbf{x}_j|$ produces off-diagonal instantaneous blocks, and the results below hold for general $B_{ij}$. Inserting $\zeta(t)=\hat\zeta\,e^{\lambda t}$ gives $\Delta(\lambda)\hat\zeta=0$ with the characteristic matrix
\begin{equation}
\Delta(\lambda)_{ij}=\bigl(\lambda^2M+\lambda\bigr)\delta_{ij}-B_{ij}-A_{ij}\,e^{-\lambda\tau^*_{ij}},
\label{eq:charmat}
\end{equation}
and eigenvalues are the roots of $\det\Delta(\lambda)=0$. Setting $m=\mu=0$ and $c\to\infty$ yields the Jacobian of the overdamped instantaneous model,
\begin{equation}
\mathcal{J}_0=\Bigl[B_{ij}+A_{ij}\Bigr].
\label{eq:J0}
\end{equation}

\subsection{Zero-crossing invariance}

\emph{Theorem 1.} $\Delta(0)=-\mathcal{J}_0$ for all $m,\mu\ge0$ and all $c>0$. Consequently, (i) $\lambda=0$ is a root of the characteristic equation if and only if $\mathcal{J}_0$ is singular, and $\ker\Delta(0)=\ker\mathcal{J}_0$; (ii) along any path in parameter space, an eigenvalue can reach the imaginary axis at the origin only where $\mathcal{J}_0$ is singular, a condition that involves neither the inertias nor the signal speed.

\emph{Proof.} At $\lambda=0$ the inertial and damping terms vanish and every factor $e^{-\lambda\tau^*_{ij}}$ equals unity, irrespective of the values of the delays. Statements (i) and (ii) follow at once. $\square$

Continuous symmetries (rigid translations and, in the plane, rotations of the swarm, and a global phase shift) give $\mathcal{J}_0$ a null space for every choice of parameters. The corresponding roots $\lambda=0$ are neutral, and Theorem~1 concerns the eigenvalues that reach the origin in addition to them. Equation~\eqref{eq:linear} is of retarded type when $m,\mu>0$ (the highest derivative is not delayed), as well as when $m=\mu=0$. Its roots therefore depend continuously on parameters, and only finitely many of them lie in any right half-plane $\Re\lambda\ge\sigma$~\cite{hale1993,michiels2007}. A change in the number of unstable eigenvalues thus requires a crossing of the imaginary axis. Theorem~1 sorts all such crossings into two classes. Steady crossings at $\lambda=0$ occur on manifolds that are the same as for the overdamped instantaneous model. Oscillatory (Hopf) crossings at $\lambda=\pm i\Omega$ with $\Omega\neq0$ are the only ones that move with $m$, $\mu$ and $c$. For inertia alone, and a common mass, the analogous statement is that inertia can move a stability boundary only through modes whose overdamped eigenvalue is complex~\cite{ray2026}. Theorem~1 fixes where a real root passes through the origin, but not how fast it moves or in which direction. Both follow from a first-order expansion. Let $\gamma$ be a simple real eigenvalue of $\mathcal{J}_0$ close to zero, with right and left eigenvectors $\mathsf r$ and $\mathsf l$. Expanding $\Delta(\lambda)=-\mathcal{J}_0+\lambda\Delta'(0)+O(\lambda^2)$ and projecting onto $\mathsf l$ gives the delayed root
\begin{equation}
\lambda\simeq\frac{\gamma\,\mathsf l^{\mathsf T}\mathsf r}{\mathsf l^{\mathsf T}\Delta'(0)\,\mathsf r},\qquad \Delta'(0)_{ij}=\delta_{ij}\,I+A_{ij}\,\tau^*_{ij},
\label{eq:slowroot}
\end{equation}
where we used $\frac{d}{d\lambda}(\lambda^2M+\lambda)|_0=I$. Inertia therefore does not enter at this order, while the delays rescale the rate by the delay-weighted coupling projected on the critical mode. As long as $\mathsf l^{\mathsf T}\Delta'(0)\mathsf r/\mathsf l^{\mathsf T}\mathsf r>0$, the delayed root has the sign of $\gamma$, and the steady boundary separates the same stable and unstable sides as in the instantaneous model. For the case examined in Sec.~\ref{sec:freq} this factor is positive. A negative value would reverse the direction of the crossing, so Theorem~1 alone does not exclude this possibility. The theorem explains why the zero-eigenvalue boundaries found in uniformly delayed one-dimensional models are independent of the delay~\cite{okeeffe2026delay}. It also predicts that this independence persists for distributed, state-dependent delays and in the presence of inertia. In particular, every static state of the overdamped model that is stable for some delay and inertia has the same steady stability boundaries as its overdamped instantaneous counterpart. Unless the factor in Eq.~\eqref{eq:slowroot} changes sign, what delay and inertia can do is to open Hopf windows inside regions that the instantaneous theory declares stable, and to slow down or speed up steady instabilities without moving their onset.

\subsection{Scalar prototype}
\label{sec:prototype}

The one-dimensional async state (Sec.~\ref{sec:1d}), the uniform mode of the two-dimensional crystal (Sec.~\ref{sec:sync}) and the uniform phase mode of the two-dimensional async disk (Sec.~\ref{sec:async2d}) all reduce to the scalar characteristic equation
\begin{equation}
m\lambda^2+\lambda=a\,\hat g(\lambda),\qquad \hat g(\lambda)=\int_0^\infty g(\tau)\,e^{-\lambda\tau}\,d\tau,
\label{eq:scalar}
\end{equation}
where $g$ is a normalized delay distribution and $a<0$, so that the undelayed root $\lambda=a$ ($m=0$) or $\lambda=(-1\pm\sqrt{1+4ma})/2m$ lies in the left half-plane. By Theorem~1, $\lambda=0$ is never a root for $a\neq0$, so loss of stability can occur only through a Hopf crossing $\lambda=i\Omega$.

\emph{Uniform delay}, $\hat g=e^{-\lambda\tau}$. Setting $\lambda=i\Omega$,
\begin{equation}
-m\Omega^2+i\Omega=a\cos\Omega\tau-ia\sin\Omega\tau .
\end{equation}
Taking the squared modulus of both sides eliminates $\tau$:
\begin{equation}
m^2\Omega^4+\Omega^2-a^2=0\ \Rightarrow\ \Omega_H^2=\frac{\sqrt{1+4m^2a^2}-1}{2m^2}.
\label{eq:OmH_unif}
\end{equation}
The real and imaginary parts then give $\cos\Omega\tau=m\Omega^2/|a|>0$ and $\sin\Omega\tau=\Omega/|a|>0$. Both are positive, so the first crossing lies in the first quadrant:
\begin{equation}
\tau_H(m)=\frac{1}{\Omega_H}\arctan\frac{1}{m\Omega_H}.
\label{eq:tauH_unif}
\end{equation}
For $m\to0$, $\Omega_H\to|a|$ and $\tau_H\to\pi/(2|a|)$, which is the classical Hayes threshold~\cite{hayes1950}. For $m\to\infty$, $\Omega_H^2\simeq|a|/m$, $\arctan(1/m\Omega_H)\simeq1/(m\Omega_H)$, and
\begin{equation}
\tau_H\to\frac{1}{m\Omega_H^2}=\frac{1}{|a|}.
\label{eq:unif_asym}
\end{equation}
Inertia therefore lowers the critical delay by up to a factor $2/\pi$. At the same time the frequency of the emerging oscillation decreases as $\sqrt{|a|/m}$.

\emph{Uniformly distributed delay}, $g=T^{-1}\mathbf{1}_{[0,T]}$, $\hat g=(1-e^{-\lambda T})/(\lambda T)$. This is the kernel produced by a propagation delay when partners are distributed uniformly in distance over the interaction range (Sec.~\ref{sec:1d}). Multiplying Eq.~\eqref{eq:scalar} by $\lambda T$ gives
\begin{equation}
\lambda^2T(m\lambda+1)=a\bigl(1-e^{-\lambda T}\bigr).
\end{equation}
With $\lambda=i\Omega$ and $\varphi=\Omega T$, the real and imaginary parts read
\begin{equation}
\Omega\varphi=|a|(1-\cos\varphi),\qquad m\Omega^2\varphi=|a|\sin\varphi .
\label{eq:dist_reim}
\end{equation}
Their ratio gives $m\Omega=\sin\varphi/(1-\cos\varphi)=\cot(\varphi/2)$. The first relation gives $\Omega=2|a|\sin^2(\varphi/2)/\varphi$. Eliminating $\Omega$, the crossing phase $\varphi_H\in(0,\pi]$ solves
\begin{equation}
\varphi\cos\frac{\varphi}{2}=2m|a|\sin^3\frac{\varphi}{2},
\label{eq:phiH}
\end{equation}
and the critical maximal delay is
\begin{equation}
T_H=\frac{\varphi_H}{\Omega_H}=\frac{\varphi_H^2}{2|a|\sin^2(\varphi_H/2)} .
\label{eq:TH}
\end{equation}
Dividing Eq.~\eqref{eq:phiH} by $\sin^3(\varphi/2)$ shows that $\varphi_H$ solves $h(\varphi)=2m|a|$ with $h(\varphi)=\varphi\cos(\varphi/2)/\sin^3(\varphi/2)$. Since $h$ decreases monotonically from $+\infty$ at $\varphi\to0^+$ to $0$ at $\varphi=\pi$, the root is unique for every $m>0$ and moves towards $0$ as $m$ grows. For $m=0$, Eq.~\eqref{eq:dist_reim} gives $\sin\varphi=0$, hence $\varphi_H=\pi$ and
\begin{equation}
T_H(0)=\frac{\pi^2}{2|a|},
\label{eq:TH0}
\end{equation}
so the mean delay at onset, $T_H/2=\pi^2/(4|a|)$, is $\pi/2$ times the uniform-delay threshold. For $m\to\infty$, Eq.~\eqref{eq:phiH} gives $\varphi_H^2\simeq4/(m|a|)$ and $T_H\to2/|a|$, so the mean delay tends to $1/|a|$, the same limit as in Eq.~\eqref{eq:unif_asym}.

\emph{Large-inertia universality.} This coincidence is not accidental. For an arbitrary delay distribution with finite mean $\bar\tau$, the Hopf frequency vanishes as $m\to\infty$, and the expansion $\hat g(i\Omega)=1-i\Omega\bar\tau+O(\Omega^2)$ inserted in Eq.~\eqref{eq:scalar} yields, to leading order, $-m\Omega^2=a$ from the real part and $\Omega=-a\Omega\bar\tau$ from the imaginary part. Hence
\begin{equation}
\Omega_H\simeq\sqrt{|a|/m},\qquad \bar\tau_H\to\frac{1}{|a|}\qquad(m\to\infty),
\label{eq:universal}
\end{equation}
independently of the shape of $g$. Strongly inertial swarmalators respond only to the mean delay, while weakly inertial ones resolve its full distribution. Distributed delays are more benign than a uniform one in the overdamped limit, but the advantage disappears as inertia grows.

\section{Exactly solvable one-dimensional reduction}
\label{sec:1d}

\subsection{Ring model}

Following Refs.~\cite{okeeffe2022ring,okeeffe2026delay}, we replace the plane by a ring, $x_i\in\mathbb{S}^1$, and the OHS interaction functions by their lowest Fourier harmonics:
\begin{align}
m\ddot x_i+\dot x_i&=\frac{J}{N_i}\sum_{j\in\mathcal{N}_i}\sin(\tilde x_j-x_i)\cos(\tilde\theta_j-\theta_i),\label{eq:1dx}\\
\mu\ddot\theta_i+\dot\theta_i&=\frac{K}{N_i}\sum_{j\in\mathcal{N}_i}\sin(\tilde\theta_j-\theta_i)\cos(\tilde x_j-x_i),\label{eq:1dth}
\end{align}
with $\tilde x_j=x_j(t-\tau_{ij})$, $\tilde\theta_j=\theta_j(t-\tau_{ij})$, $\tau_{ij}=d_{ij}/c$, where $d_{ij}\in[0,\pi]$ is the arc distance between $x_i$ and $x_j$, and $\mathcal{N}_i=\{j:d_{ij}\le r\}$ with $0<r\le\pi$. For $m=\mu=0$, $r=\pi$ and a uniform delay $\tau$, Eqs.~\eqref{eq:1dx}--\eqref{eq:1dth} coincide with the model of O'Keeffe and Hindes~\cite{okeeffe2026delay}. For $c\to\infty$ they reduce to an inertial ring model of the type studied in Ref.~\cite{okeeffe2026inertia}.

\subsection{Linearization of the async state}

In the static async state, positions and phases are independently and uniformly distributed and all swarmalators are at rest. The base force vanishes in the continuum limit. For example, the average of $\sin u\cos v$ over $u\in[-r,r]$ and $v\in[0,2\pi)$ vanishes because the integrand is odd in $u$ and the delay depends only on $|u|$. We perturb each swarmalator according to its unperturbed coordinates,
\begin{equation}
x_i(t)=x_i^*+\alpha(x_i^*,\theta_i^*,t),\qquad \theta_i(t)=\theta_i^*+\beta(x_i^*,\theta_i^*,t),
\end{equation}
which is a Lagrangian description that is natural for a cold (zero-velocity) base state; the same labelling was used for the asymmetrically delayed ring model in Ref.~\cite{djeudjo2026asym}. By Lemma~1 the partner perturbations are evaluated at the frozen delays $|u|/c$, where $u=x_j^*-x_i^*$ and $v=\theta_j^*-\theta_i^*$. Expanding Eq.~\eqref{eq:1dx} to first order gives
\begin{align}
m\ddot\alpha_i+\dot\alpha_i=\frac{J}{N_i}\sum_{j}\Bigl[&\cos u\cos v\,\bigl(\alpha_j^{\tau}-\alpha_i\bigr)\nonumber\\
&-\sin u\sin v\,\bigl(\beta_j^{\tau}-\beta_i\bigr)\Bigr],
\label{eq:1dlin}
\end{align}
where the superscript $\tau$ denotes evaluation at $t-|u|/c$. In the continuum limit $N_i^{-1}\sum_j\to\langle\cdot\rangle\equiv(2r)^{-1}(2\pi)^{-1}\int_{-r}^{r}du\int_0^{2\pi}dv$. The self terms carry the averages $\langle\cos u\cos v\rangle$ and $\langle\sin u\sin v\rangle$, both of which vanish by the $v$ integration. We expand in normal modes $\alpha=\hat\alpha\,e^{i(px+q\theta)+\lambda t}$, $\beta=\hat\beta\,e^{i(px+q\theta)+\lambda t}$, with integers $p,q$, and use the elementary averages
\begin{align}
\frac{1}{2\pi}\!\int_0^{2\pi}\!\!\cos v\,e^{iqv}dv&=\tfrac12\delta_{|q|,1},\nonumber\\
\frac{1}{2\pi}\!\int_0^{2\pi}\!\!\sin v\,e^{iqv}dv&=\tfrac{iq}{2}\delta_{|q|,1},
\end{align}
together with
\begin{align}
\frac{1}{2r}\int_{-r}^{r}\cos u\,e^{ipu}e^{-s|u|}du&=\frac1r\int_0^r\cos u\cos pu\,e^{-su}du\nonumber\\&\equiv C_p(s),\label{eq:Cp}\\
\frac{1}{2r}\int_{-r}^{r}\sin u\,e^{ipu}e^{-s|u|}du&=\frac ir\int_0^r\sin u\sin pu\,e^{-su}du\nonumber\\&\equiv iS_p(s),\label{eq:Sp}
\end{align}
where $s=\lambda/c$, since $e^{\lambda(t-|u|/c)}=e^{\lambda t}e^{-s|u|}$. The coefficient of $\hat\beta$ is $-\tfrac{iq}{2}\cdot iS_p=\tfrac q2S_p$. Treating Eq.~\eqref{eq:1dth} identically, for $|q|=1$ we obtain the closed pair
\begin{align}
(m\lambda^2+\lambda)\hat\alpha&=\frac J2\bigl[C_p(s)\hat\alpha+q\,S_p(s)\hat\beta\bigr],\nonumber\\
(\mu\lambda^2+\lambda)\hat\beta&=\frac K2\bigl[C_p(s)\hat\beta+q\,S_p(s)\hat\alpha\bigr],
\label{eq:pair}
\end{align}
whereas modes with $|q|\neq1$ obey $(m\lambda^2+\lambda)\hat\alpha=0$ and are neutral, as in the overdamped case~\cite{okeeffe2026delay}. With $P_m=m\lambda^2+\lambda$, $P_\mu=\mu\lambda^2+\lambda$ and $q^2=1$, the characteristic equation of the mode $p$ is
\begin{equation}
\Delta_p(\lambda)\equiv\Bigl(P_m-\tfrac J2C_p\Bigr)\Bigl(P_\mu-\tfrac K2C_p\Bigr)-\tfrac{JK}{4}S_p^2=0 .
\label{eq:Deltap}
\end{equation}
The kernels follow from $I_k(s)=\int_0^r\cos(ku)e^{-su}du$ via $\cos u\cos pu=\tfrac12[\cos(p-1)u+\cos(p+1)u]$ and $\sin u\sin pu=\tfrac12[\cos(p-1)u-\cos(p+1)u]$:
\begin{equation}
C_p=\frac{I_{p-1}+I_{p+1}}{2r},\qquad S_p=\frac{I_{p-1}-I_{p+1}}{2r},
\label{eq:CpSp}
\end{equation}
\begin{equation}
I_k(s)=\frac{s+e^{-sr}\bigl(k\sin kr-s\cos kr\bigr)}{s^2+k^2},\quad I_0(s)=\frac{1-e^{-sr}}{s},
\label{eq:Ik}
\end{equation}
(the derivation is given in Appendix~\ref{app:kernels}). In the undelayed limit $I_k(0)=\sin(kr)/k$ and $I_0(0)=r$.

\subsection{Uniform delay}
\label{sec:1d_uniform}

Replacing the distance-dependent factor $e^{-s|u|}$ by a constant $e^{-\lambda\tau}$ and setting $r=\pi$ gives $C_1=S_1=e^{-\lambda\tau}/2$ and $C_p=S_p=0$ for $p\ge2$. Equation~\eqref{eq:Deltap} then becomes, since the terms proportional to $e^{-2\lambda\tau}$ cancel,
\begin{equation}
P_mP_\mu=\frac{e^{-\lambda\tau}}{4}\bigl(KP_m+JP_\mu\bigr).
\label{eq:unif1d}
\end{equation}
For $m=\mu$ this factorizes into $P=0$ (a neutral mode) and
\begin{equation}
m\lambda^2+\lambda=a\,e^{-\lambda\tau},\qquad a=\frac{J+K}{4},
\label{eq:hayes1d}
\end{equation}
which is the scalar prototype with uniform delay. Its undelayed root changes sign at $J+K=0$; this is the zero-crossing boundary of Theorem~1, and it is independent of $\tau$~\cite{okeeffe2026delay}. For $J+K<0$, however, Eq.~\eqref{eq:hayes1d} has a Hopf crossing at the delay $\tau_H$ of Eq.~\eqref{eq:tauH_unif}, which equals $2\pi/|J+K|$ in the overdamped limit. Beyond it async is linearly unstable, even though both couplings may be repulsive.

This boundary is known. In the sum--difference form of Ref.~\cite{okeeffe2026delay}, the coefficient of the $\xi=x+\theta$ channel is $K_{\rm OH}=(J+K)/2$, so that $a=K_{\rm OH}/2$, and Eq.~\eqref{eq:hayes1d} at $m=0$ is their characteristic equation $\lambda e^{\lambda\tau}=K_{\rm OH}/2$. The overdamped Hopf boundary $\tau_H=\pi/|K_{\rm OH}|$ is then the boundary $K_c=-\pi/\tau$ at which O'Keeffe, Djeudjo and Hindes found the async state to bifurcate into a family of unsteady states that includes a limit cycle, an irregular unsteady regime and a partially synchronized state~\cite{okeeffe2026delay}. The same strip, $-\pi/\tau<K_{\rm OH}<0$, is recovered as the zero-frequency limit of the delayed model with a common intrinsic frequency~\cite{okeeffe2026freq}, and it is visible in the bifurcation diagrams of the symmetrically delayed model in Ref.~\cite{djeudjo2026asym}. What Eqs.~\eqref{eq:hayes1d} and \eqref{eq:tauH_unif} add to these results is the effect of inertia. With $m=\mu>0$ the Hopf delay is lowered from $\pi/|K_{\rm OH}|$ towards $2/|K_{\rm OH}|$, and the frequency of the emerging oscillation decreases as $\sqrt{|K_{\rm OH}|/2m}$. The steady boundary $K_{\rm OH}=0$ is unaffected, in agreement with Theorem~1 and with the inertia-independence of the async threshold of the undelayed ring model~\cite{okeeffe2026inertia}. We test the inertial boundary in Sec.~\ref{sec:1d_numerics} and Fig.~\ref{fig:1d}(d).

\subsection{Propagation delay: an exact reduction}
\label{sec:1d_prop}

We now return to the propagation delay and consider the symmetric case $J=K$, $m=\mu$, for which Eq.~\eqref{eq:Deltap} factorizes as
\begin{equation}
\Bigl[P-\tfrac J2\bigl(C_p+S_p\bigr)\Bigr]\Bigl[P-\tfrac J2\bigl(C_p-S_p\bigr)\Bigr]=0 .
\label{eq:factor}
\end{equation}
By Eq.~\eqref{eq:CpSp}, $C_p\pm S_p=I_{p\mp1}/r$, and in particular, for $p=1$,
\begin{equation}
C_1+S_1=\frac{I_0(s)}{r}=\frac{1-e^{-\lambda T}}{\lambda T},\qquad T=\frac rc .
\label{eq:uniformdist}
\end{equation}
The first factor of Eq.~\eqref{eq:factor} is therefore exactly the scalar prototype~\eqref{eq:scalar} with a delay distributed uniformly on $[0,T]$ and $a=J/2$. The origin of the uniform distribution is geometric: in the async state partners are spread uniformly in distance, and the propagation delay maps distance linearly onto delay. Combining Eqs.~\eqref{eq:phiH}--\eqref{eq:TH0}, the critical signal speed is
\begin{equation}
c_H=\frac{r}{T_H},\qquad c_H\bigr|_{m=0}=\frac{2r|a|}{\pi^2}=\frac{r|J|}{\pi^2},
\label{eq:cH}
\end{equation}
and async is stable for $c>c_H$ and unstable for $c<c_H$ (provided no other mode becomes unstable first, see below). For $J=K=-1$ and $r=\pi$ this gives $c_H=1/\pi$ and $\Omega_H=1/\pi$ at $m=0$. Inertia raises $c_H$, that is, it destabilizes. As $m\to\infty$, $c_H\to r|a|/2$ by Eq.~\eqref{eq:universal}.

The second factor of Eq.~\eqref{eq:factor} and the modes $p\ge2$ have to be checked separately. At $s=0$ the second factor for $p$ gives the undelayed eigenvalue $\lambda=(J/2)\sin\bigl((p+1)r\bigr)/\bigl((p+1)r\bigr)$, and the first factor for $p\geq2$ gives $(J/2)\sin\bigl((p-1)r\bigr)/\bigl((p-1)r\bigr)$. For $J<0$ the undelayed async state is stable only if $\sin(kr)\ge0$ for every integer $k\ge1$, which on $(0,\pi]$ holds only for $r=\pi$. The Fourier transform of the box-shaped interaction kernel has negative lobes, so for $r<\pi$ the symmetric async state is unstable to a finite-wavenumber mode already without delay. This is a steady instability of the instantaneous model and, by Theorem~1, it is unaffected by delay or inertia. We therefore study async at $r=\pi$, where the finite range of the delays still enters through $T=r/c$. For $r=\pi$ all factors other than the first one for $p=1$ have $\lambda=0$ as their only undelayed root. For $p\le8$ and $m=\mu\in\{0,1,2,5\}$ we verified, by the argument principle (Appendix~\ref{app:numerics}) and by a high-precision root search, that none of them acquires roots with positive real part on either side of the $p=1$ Hopf crossing.

\section{Numerical tests of the one-dimensional theory}
\label{sec:1d_numerics}

\begin{figure*}[t]
\includegraphics[width=0.92\textwidth]{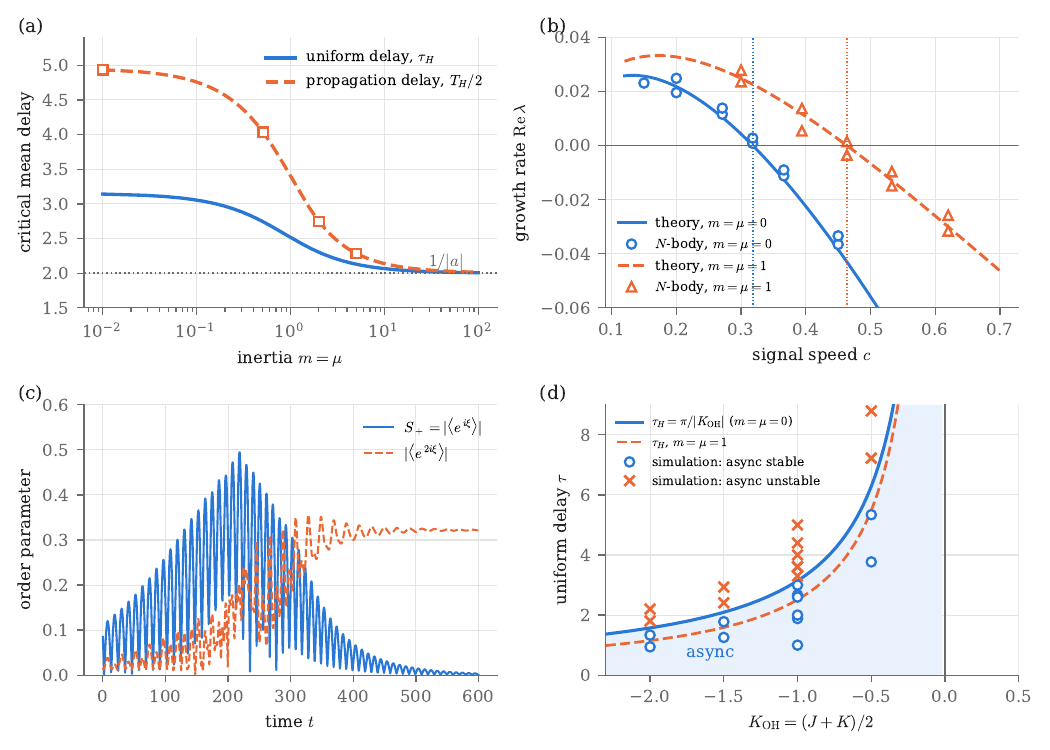}
\caption{One-dimensional reduction, $J=K=-1$ ($a=-1/2$). (a) Critical mean delay versus inertia $m=\mu$ for a uniform delay [$\tau_H$, Eq.~\eqref{eq:tauH_unif}] and for the propagation delay with $r=\pi$ [$T_H/2$, Eqs.~\eqref{eq:phiH}--\eqref{eq:TH}]. Open squares: Hopf thresholds located numerically from the full characteristic equation~\eqref{eq:Deltap}. Both curves approach the universal limit $1/|a|$ of Eq.~\eqref{eq:universal}. The point $m=0$ is plotted at $10^{-2}$. (b) Growth rate of the async state versus signal speed: real part of the rightmost root of Eq.~\eqref{eq:Deltap} (lines) and $N$-body simulations with distance-dependent retardation ($N=400$, two realizations per point; symbols). Dotted vertical lines mark the closed-form thresholds $c_H=1/\pi$ ($m=0$) and $c_H=0.464$ ($m=1$). (c) Nonlinear evolution below threshold ($c=0.271$, $m=0$): the first harmonic $S_+$ of $\xi=x+\theta$ grows and collapses, while the second harmonic saturates. (d) Async state of the uniformly delayed model in the $(K_{\rm OH},\tau)$ plane, with $K_{\rm OH}=(J+K)/2$. Shaded: linearly stable region bounded by the overdamped Hopf curve $\tau_H=\pi/|K_{\rm OH}|$ (solid), i.e.\ $K_c=-\pi/\tau$ of Ref.~\cite{okeeffe2026delay}. Dashed: the inertial boundary for $m=\mu=1$, Eq.~\eqref{eq:tauH_unif}. Symbols: mean-field simulations ($N=2\times10^4$) classified by the sign of the measured growth rate.}
\label{fig:1d}
\end{figure*}

We first test the uniform-delay result of Sec.~\ref{sec:1d_uniform}. For a uniform delay the sums in Eqs.~\eqref{eq:1dx}--\eqref{eq:1dth} collapse onto the delayed order parameters $Z_\pm(t-\tau)=\langle e^{i(x\pm\theta)}\rangle_{t-\tau}$, which allows simulations with $N=2\times10^4$. For $J=K=-1$, so that $a=(J+K)/4=-1/2$ and both couplings are repulsive, we measured the growth rate of $S_+=|Z_+|$ out of random async initial conditions and compared it with the rightmost root $\lambda=W_0(a\tau)/\tau$ of Eq.~\eqref{eq:hayes1d} at $m=0$, where $W_0$ is the principal branch of the Lambert function. For $\tau=1$, $2$, $2.6$, $3$, $3.3$, $3.6$ and $4$ the measured rates are $-0.813$, $-0.154$, $-0.049$, $-0.009$, $+0.013$, $+0.029$ and $+0.041$, against $-0.794$, $-0.159$, $-0.052$, $-0.011$, $+0.011$, $+0.027$ and $+0.043$. The sign change between $\tau=3.0$ and $3.3$ brackets $\tau_H=\pi$. For $\tau>\tau_H$ the async state is destroyed and $S_+$ saturates at unity. With inertia, $m=\mu=1$, Eq.~\eqref{eq:tauH_unif} predicts $\tau_H=2.513$. We measure a rate of $-0.021$ at $\tau=2.21$ and $+0.018$ at $\tau=2.81$. Figure~\ref{fig:1d}(d) places these results in the $(K_{\rm OH},\tau)$ plane used in Ref.~\cite{okeeffe2026delay}. For $K_{\rm OH}=-0.5$, $-1$, $-1.5$ and $-2$ we ran simulations at $\tau=0.6$, $0.85$, $1.15$ and $1.4$ times $\tau_H=\pi/|K_{\rm OH}|$. In every case async decays below $\tau_H$ and grows above it, consistent with the boundary $K_c=-\pi/\tau$ of Ref.~\cite{okeeffe2026delay}. The dashed curve shows how inertia lowers this boundary.

We next test the propagation-delay theory of Sec.~\ref{sec:1d_prop} by integrating the full $N$-body equations with distance-dependent retardation ($N=400$, $r=\pi$, $J=K=-1$). Figure~\ref{fig:1d}(b) shows the linear growth rate of $S=(S_+^2+S_-^2)^{1/2}$, extracted from two independent random initial conditions per point. It is compared with the real part of the rightmost root of Eq.~\eqref{eq:Deltap} for $m=\mu=0$ and $m=\mu=1$. The simulations reproduce both the decay rates on the stable side and the growth rates on the unstable side. For example, at $m=0$ the theory gives $-0.0384$, $-0.0125$ and $+0.0105$ at $c=0.45$, $0.366$ and $0.271$, while the two realizations give $(-0.037,-0.033)$, $(-0.011,-0.009)$ and $(+0.012,+0.014)$. The measured rates change sign at the closed-form thresholds $c_H=1/\pi\approx0.318$ ($m=0$) and $c_H=0.464$ ($m=1$), the latter obtained from Eq.~\eqref{eq:phiH}. The closed-form thresholds agree (to six digits for $m=0,\,0.5,\,2,\,5$) with the values obtained by locating the imaginary-axis crossings of the full characteristic equation numerically. In particular, inertia raises the critical signal speed by about $46\%$ at $m=1$.

Figure~\ref{fig:1d}(a) summarizes the inertia dependence in terms of the critical \emph{mean} delay. For the uniform delay this is $\tau_H(m)$ of Eq.~\eqref{eq:tauH_unif}. For the propagation delay it is $T_H(m)/2$ of Eq.~\eqref{eq:TH}, with the open squares showing thresholds obtained numerically from the full characteristic equation. In the overdamped limit the propagation delay requires a mean delay larger by the factor $\pi/2$ than a uniform delay. Both curves decrease monotonically with inertia and approach the common asymptote $1/|a|=2$, as predicted by the universality argument of Eq.~\eqref{eq:universal}. At $m=5$ the two thresholds already differ by only $7\%$.

The instability saturates nonlinearly, as shown in Fig.~\ref{fig:1d}(c) for $c=0.271$, $m=0$. After an oscillatory growth phase in which $S_+$ reaches about $0.5$, the population reorganizes into a state in which the first harmonic of $\xi=x+\theta$ is suppressed ($S_+<10^{-3}$ by $t=600$) while the second harmonic is not ($|\langle e^{2i\xi}\rangle|\approx0.32$), and the positions are partially clustered ($|\langle e^{ix}\rangle|\approx0.34$). The second harmonic has settled by the end of the run, while $S_+$ is still decaying slowly. This resembles the partially synchronized state reported beyond the uniform-delay async boundary~\cite{okeeffe2026delay}. We do not attempt a classification of these post-instability states here, but we note that an order-parameter description restricted to $S_\pm$ would misidentify them as async.

\section{Two dimensions: the synchronized crystal}
\label{sec:sync}

\subsection{Finite-range crystal}

For $K>0$ and $\omega_i=0$ the instantaneous model relaxes to static sync, $\theta_i=\theta^*$ for all $i$, with positions frozen in a crystalline arrangement~\cite{okeeffe2017}. With finite-range coupling and the neighbour normalization $1/N_i$, the structure of this crystal follows from the pair force. On a synchronized configuration the bracket in Eq.~\eqref{eq:x} is a central force of magnitude $f(d)=(1+J)-1/d$. It vanishes at
\begin{equation}
a=\frac{1}{1+J},
\label{eq:a}
\end{equation}
is attractive for $d>a$ and repulsive for $d<a$. If $r>a$, a configuration in which all neighbours sit at distance $a$ is force-free, independently of $N_i$. For $a<r<\sqrt3a$ the triangular lattice with lattice constant $a$ is such a configuration, with each interior site coupled to its six nearest neighbours. If $r<a$, the attractive part of the force never acts and the population evaporates. Starting from random initial conditions, the relaxed crystals are polycrystalline and contain defects, so the distances to neighbours scatter around $a$ and the boundary sites have fewer neighbours. The bond stiffness is $f'(a)=1/a^2$, while the transverse stiffness $f(a)/a$ vanishes; the lattice is nevertheless rigid because its coordination number exceeds the Maxwell value $2d=4$.

\subsection{Decoupling of the phase sector}

Linearizing about static sync, $\theta_i=\theta^*+\delta\theta_i$, $\mathbf{x}_i=\mathbf{x}_i^*+\delta\mathbf{x}_i$, the spatial equation~\eqref{eq:x} depends on phases only through $\cos(\tilde\theta_j-\theta_i)=1-\tfrac12(\delta\tilde\theta_j-\delta\theta_i)^2+\ldots$, which carries no first-order term. In the phase equation~\eqref{eq:th}, a perturbation of the distance multiplies $\sin(\tilde\theta_j-\theta_i)$, which vanishes on the base state. Phase and position perturbations therefore decouple at linear order. Using Lemma~1, the phase sector obeys
\begin{equation}
\mu\,\delta\ddot\theta_i+\delta\dot\theta_i=K\sum_{j}\widetilde W_{ij}\bigl[\delta\theta_j(t-\tau_{ij})-\delta\theta_i(t)\bigr],
\label{eq:phasesector}
\end{equation}
with weights $\widetilde W_{ij}=1/(N_id_{ij})$ for $j\in\mathcal{N}_i$ and zero otherwise, $d_{ij}=|\mathbf{x}_i^*-\mathbf{x}_j^*|$ and $\tau_{ij}=d_{ij}/c$. This is a consensus problem on a weighted, row-normalized proximity graph with heterogeneous, geometry-dictated delays. With the weighted degree
\begin{equation}
D_i=\sum_j\widetilde W_{ij}=\Bigl\langle\frac{1}{d_{ij}}\Bigr\rangle_{j\in\mathcal{N}_i},
\end{equation}
the characteristic matrix is
\begin{equation}
\Delta(\lambda)_{ij}=\bigl(\mu\lambda^2+\lambda+KD_i\bigr)\delta_{ij}-K\widetilde W_{ij}\,e^{-\lambda\tau_{ij}} .
\label{eq:Dsync}
\end{equation}
At $\lambda=0$, $\Delta(0)=K\mathcal{L}$ with the Laplacian $\mathcal{L}={\rm diag}(D)-\widetilde W$, whose rows sum to zero. For a connected proximity graph $\mathcal{L}$ is irreducible, and $\lambda=0$ is a simple root with eigenvector $(1,\ldots,1)$. It corresponds to the global phase shift. Simplicity also holds for $\det\Delta$: if $\ell>0$ is the Perron left null vector of $\mathcal{L}$, the root near the origin satisfies $\lambda\,\ell^{\mathsf T}(I+K\,\widetilde W\circ\tau)\mathbf{1}=O(\lambda^2)$. Here $\circ$ denotes the elementwise product, and the prefactor is strictly positive.

\subsection{Delay-independent stability}

\emph{Theorem 2.} Let the proximity graph be connected. If
\begin{equation}
2\mu K D_i\le1\qquad\text{for all } i,
\label{eq:bound}
\end{equation}
then for every choice of non-negative delays $\{\tau_{ij}\}$ all roots of $\det\Delta(\lambda)=0$ other than the simple root $\lambda=0$ satisfy $\Re\lambda<0$. In particular, for $\mu=0$, static sync is linearly stable in the phase sector for every signal speed $c$.

\emph{Proof.} Suppose $\Delta(\lambda)v=0$ with $v\neq0$, $\Re\lambda\ge0$ and $\lambda\neq0$. Choose $i$ with $|v_i|=\max_j|v_j|>0$. Row $i$ gives
\begin{align}
\bigl|\mu\lambda^2+\lambda+\kappa_i\bigr|\,|v_i|&=K\Bigl|\sum_j\widetilde W_{ij}e^{-\lambda\tau_{ij}}v_j\Bigr|\nonumber\\
&\le K\sum_j\widetilde W_{ij}|v_j|\le\kappa_i|v_i|,
\end{align}
where $\kappa_i=KD_i$ and we used $|e^{-\lambda\tau}|\le1$ for $\Re\lambda\ge0$, $\tau\ge0$. Hence $|q(\lambda)|\le\kappa$ with $q(\lambda)=\mu\lambda^2+\lambda+\kappa$ and $\kappa=\kappa_i$. We show that this is impossible. Write $\lambda=\sigma+i\Omega$ with $\sigma\ge0$, and set $A=\mu(\sigma^2-\Omega^2)+\sigma$. Then $q=A+\kappa+i\Omega(1+2\mu\sigma)$ and
\begin{align}
|q|^2-\kappa^2&=A^2+2\kappa A+\Omega^2(1+2\mu\sigma)^2\nonumber\\&\ge A^2+2\kappa A+\Omega^2\equiv h(A).
\label{eq:hA}
\end{align}
If $\Omega=0$ then $\lambda=\sigma>0$ and $|q|=\mu\sigma^2+\sigma+\kappa>\kappa$. If $\Omega\ne0$, note that $A\ge-\mu\Omega^2$. On $A\ge0$, $h(A)\ge\Omega^2>0$. On $-\mu\Omega^2\le A<0$, $h$ is a convex parabola with vertex at $A=-\kappa$, so its minimum over the interval is either $h(-\mu\Omega^2)=\Omega^2(\mu^2\Omega^2+1-2\mu\kappa)$, which is positive by Eq.~\eqref{eq:bound}, or, if the vertex lies in the interval ($\mu\Omega^2\ge\kappa$), the value $h(-\kappa)=\Omega^2-\kappa^2$. In the latter case $\Omega^2\ge\kappa/\mu\ge2\kappa^2>\kappa^2$, again by Eq.~\eqref{eq:bound}. Thus $|q(\lambda)|>\kappa$ throughout the closed right half-plane minus the origin, which is a contradiction. $\square$

The argument uses only the facts that the rows of $\widetilde W$ are non-negative and sum to $D_i$, and that $|e^{-\lambda\tau}|\le1$. It is therefore insensitive to the geometry, to the heterogeneity of the delays, and to whether the delays are given by Eq.~\eqref{eq:qs} or by any other non-negative prescription. For first-order consensus the corresponding delay-independent stability is classical~\cite{earl2003}. For damped second-order agents with undelayed self-feedback and degree-normalized, delayed neighbour coupling, $\ddot x_i+c_d\dot x_i=-k_i[x_i-\sum_jP_{ij}x_j(t-\tau_{ij})]$, M\"unz, Papachristodoulou and Allg\"ower showed that $k_i<c_d^2/2$ guarantees rendezvous for arbitrary delays~\cite{munz2008}. With $c_d=1/\mu$ and $k_i=KD_i/\mu$ this is exactly the strict form of Eq.~\eqref{eq:bound}, so the sufficient part of Theorem~2 is the swarmalator version of a known control-theoretic criterion. What the swarmalator setting adds is the identification of the bound with the onset of resonance of the local phase mode, its sharpness (below), and the fact that $D_i$ is fixed by the geometry of the crystal rather than chosen as a gain.

\subsection{Sharpness and the resonance interpretation}

The bound~\eqref{eq:bound} has a transparent meaning. For a single node, $|q(i\Omega)|^2=(\kappa-\mu\Omega^2)^2+\Omega^2$ is the inverse squared gain of a damped oscillator driven at frequency $\Omega$, normalized so that $|q(0)|=\kappa$. The condition $|q(i\Omega)|\ge\kappa$ for all $\Omega$ means that the oscillator never amplifies a periodic drive above its static response. Expanding,
\begin{equation}
|q(i\Omega)|^2-\kappa^2=\Omega^2\bigl(\mu^2\Omega^2+1-2\mu\kappa\bigr),
\end{equation}
which is non-negative for all $\Omega$ exactly when $2\mu\kappa\le1$. In terms of the damping ratio $\zeta=1/(2\sqrt{\mu\kappa})$ of the local phase mode, this is $\zeta\ge1/\sqrt2$, the textbook condition for the absence of a resonance peak. The delayed neighbour signal acts as a periodic drive returned through the network with unit gain and arbitrary phase. A loop instability is possible only if the local mode has a resonant gain larger than unity. The bound is the onset of resonance, not the onset of underdamping ($\zeta<1$).

The bound is sharp. Consider a regular configuration in which all bonds have the same length $d$, so that $D_i=1/d$, all delays equal $\tau=d/c$, and the normalized adjacency $P=\widetilde W/D$ has eigenvalues $\varkappa\in[-1,1]$. Equation~\eqref{eq:Dsync} then reduces, mode by mode, to
\begin{equation}
\mu\lambda^2+\lambda+\kappa=\kappa\varkappa\,e^{-\lambda\tau},\qquad \kappa=K/d .
\label{eq:modeeq}
\end{equation}
On the imaginary axis the modulus condition gives the quadratic in $\Omega^2$
\begin{equation}
\mu^2\Omega^4+(1-2\beta)\,\Omega^2+\kappa^2(1-\varkappa^2)=0,\qquad\beta=\mu\kappa,
\label{eq:quartic}
\end{equation}
together with $\cos\Omega\tau=(\kappa-\mu\Omega^2)/(\kappa\varkappa)$ and $\sin\Omega\tau=-\Omega/(\kappa\varkappa)$. The uniform mode $\varkappa=1$, present for every graph, has the crossing frequency
\begin{equation}
\Omega_H^2=\frac{2\beta-1}{\mu^2},
\end{equation}
which is real precisely when $\beta>1/2$. Since $\sin\Omega\tau<0$ for this mode, the first crossing occurs at
\begin{equation}
\tau_H^{(+)}=\frac{\mu}{\sqrt{2\beta-1}}\Bigl[2\pi-\arccos\Bigl(\frac1\beta-1\Bigr)\Bigr],\qquad c_H=\frac{d}{\tau_H^{(+)}} .
\label{eq:tauplus}
\end{equation}
A mode with $\varkappa<0$ crosses with $\sin\Omega\tau>0$, i.e.\ in the first half-period, and therefore at a shorter delay, but Eq.~\eqref{eq:quartic} admits real roots only if $(2\beta-1)^2\ge4\beta^2(1-\varkappa^2)$. For a bipartite graph, $\varkappa=-1$ exists (for the dimer it is the anti-phase mode) and gives
\begin{equation}
\tau_H^{(-)}=\frac{\mu}{\sqrt{2\beta-1}}\arccos\Bigl(1-\frac1\beta\Bigr).
\end{equation}
The triangular lattice is not bipartite. Its spectrum is bounded below by $\varkappa_{\min}=-1/2$ at the corner of the Brillouin zone, and that mode can cross only for $\beta\ge2+\sqrt3$. Minimizing the crossing delay over the band $\varkappa\in[-\tfrac12,1]$ [Fig.~\ref{fig:sync}(b)] shows that for $\tfrac12<\beta<2+\sqrt3$ the first mode to destabilize is the uniform one, $\varkappa=1$. The swarmalators then undergo a collective, in-phase oscillation of their phases about the synchronized value, a phase ``breathing'' of the crystal. For larger $\beta$, the frustrated three-sublattice mode at $\varkappa=-1/2$ takes over and destabilizes at markedly shorter delays.

\subsection{Numerical tests on a relaxed crystal}

\begin{figure*}[t]
\includegraphics[width=0.92\textwidth]{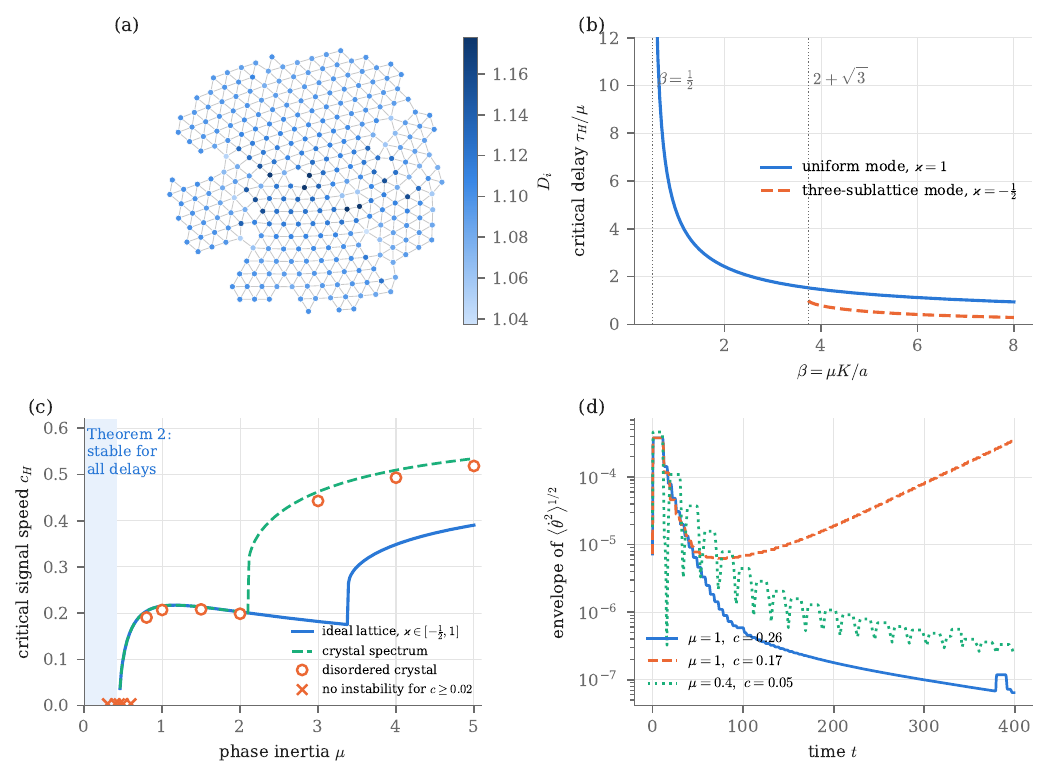}
\caption{Synchronized crystal in two dimensions ($J=0.1$, $K=1$, $r=1$, $m=0$). (a) Relaxed crystal of $N=300$ swarmalators with its proximity graph; colour shows the weighted degree $D_i$. (b) Critical delay of the uniform ($\varkappa=1$) and three-sublattice ($\varkappa=-\tfrac12$) modes of an ideal lattice, Eqs.~\eqref{eq:modeeq}--\eqref{eq:tauplus}, as a function of $\beta=\mu K/a$. (c) Critical signal speed versus phase inertia. Lines: mode formula minimized over the ideal triangular band (solid) and over the actual adjacency spectrum of the crystal in (a) (dashed). Circles: thresholds from the linearized delayed phase equations on the crystal. Crosses: no instability for $c\ge0.02$. The shaded region is the delay-independent stability domain of Theorem~2, $\mu\le1/(2KD_{\max})$. (d) Full nonlinear simulations started from the crystal with phase perturbations of amplitude $10^{-3}$: envelope (running maximum over $\Delta t=10$) of the root-mean-square phase velocity.}
\label{fig:sync}
\end{figure*}

We relaxed $N=300$ swarmalators with $J=0.1$, $K=1$, $r=1$, $m=\mu=0$ and $c\to\infty$ from random initial conditions until the mean speed fell below $2\times10^{-4}$. The resulting synchronized crystal [Fig.~\ref{fig:sync}(a)] is a polycrystalline patch of triangular lattice with mean bond length $0.9087$, in agreement with $a=1/(1+J)=0.9091$ from Eq.~\eqref{eq:a}, and a bond-length scatter of $2.8\%$. Sites have $5.3$ neighbours on average. The weighted degrees $D_i$ have mean $1.101\simeq1/a$ and maximum $1.178$, so Theorem~2 guarantees delay-independent phase stability for $\mu\le\mu^*=1/(2KD_{\max})=0.425$.

To locate the delay-induced instability we integrated the linearized phase-sector equations~\eqref{eq:phasesector} on this crystal, with the exact geometric delays $\tau_{ij}=d_{ij}/c$, and extracted the dominant growth rate of the root-mean-square phase velocity. The neutral global phase shift does not contribute to this observable. For each $\mu$ we scanned $c$ downward from $1$ to $0.02$ and refined the first sign change by bisection. The resulting critical signal speeds are shown in Fig.~\ref{fig:sync}(c) together with two predictions. The first is the ideal-lattice prediction obtained by minimizing $\tau_H$ over the triangular-lattice band $\varkappa\in[-\tfrac12,1]$ with $\kappa=K\bar D$ and $\tau=\bar d/c$. The second uses the same mode formula but replaces the band by the actual eigenvalues $\varkappa_n$ of the crystal's normalized adjacency matrix $P=\mathrm{diag}(D)^{-1}\widetilde W$.

Three regimes emerge. For $\mu\le0.45$ no instability occurs down to $c=0.02$, as required by Theorem~2 for $\mu\le0.425$. For $0.8\le\mu\le2$ the crystal destabilizes through the uniform mode, at $c_H=0.191$, $0.207$, $0.208$ and $0.199$ for $\mu=0.8$, $1$, $1.5$ and $2$. The corresponding predictions of Eq.~\eqref{eq:tauplus} are $0.205$, $0.216$, $0.214$ and $0.203$, which lie $2$--$7\%$ above the measured values. The window $0.45<\mu<0.8$ is resonant for the ideal lattice. Its growth rates are, however, intrinsically small: the uniform-mode equation predicts maximal rates of $3\times10^{-4}$ at $\mu=0.5$ and $3\times10^{-3}$ at $\mu=0.6$. On the disordered crystal, long integrations ($t=5000$) at $\mu=0.6$ give rates of $-1.9\times10^{-3}$, $+3\times10^{-5}$ and $-4\times10^{-4}$ at $c=0.15$, $0.10$ and $0.07$. To identify the cause, we repeated these integrations on the same graph with every bond length set to the mean $\bar d$, so that topology and coordination are unchanged but weights and delays are uniform. The instability then reappears, with rates $+1.8\times10^{-4}$, $+1.8\times10^{-3}$ and $+7\times10^{-4}$ at the same three signal speeds. The weak resonance just above $\beta=\tfrac12$ is therefore suppressed by the $3\%$ scatter of bond lengths, which detunes the loop phase $\Omega\tau_{ij}$ from bond to bond, and not by the topological disorder. For $\mu\ge3$, finally, the measured thresholds jump to much larger signal speeds: $c_H=0.443$, $0.493$ and $0.518$ for $\mu=3$, $4$ and $5$. The ideal-lattice prediction ($0.182$, $0.349$, $0.390$) fails here. The reason is that the crystal's adjacency spectrum extends below the triangular-lattice minimum, to $\varkappa_{\min}=-0.620$, with $21$ eigenvalues below $-\tfrac12$. The corresponding eigenvectors are localized on sites with irregular coordination ($N_i\neq6$, $39\%$ of all sites, at grain boundaries and the edge), which carry $61$--$97\%$ of their weight (median $90\%$), and have participation ratios between $5$ and $72$ (median $21$), compared with $166$ for the extended mode with the largest nontrivial eigenvalue. These staggered modes satisfy the reality condition of Eq.~\eqref{eq:quartic} already for $\beta\ge2.32$ instead of $2+\sqrt3$, and they cross at shorter delays than the uniform mode. With the crystal spectrum, the mode formula predicts $c_H=0.463$, $0.510$ and $0.534$, within $5\%$ of the measured values. Structural disorder thus acts in opposite directions in the two regimes: it suppresses the weak uniform resonance near the bound and promotes the staggered instability at large inertia.

\section{Common frequency: delay-induced frustration}
\label{sec:freq}

\subsection{Rotating frame}

Let all swarmalators share a natural frequency, $\omega_i=\omega\neq0$. Without delay, the substitution $\theta_i=\omega t+\varphi_i$ removes $\omega$ from Eqs.~\eqref{eq:x}--\eqref{eq:th}, because only phase differences enter. With delay, the retarded phase difference acquires an extra term. Writing $\theta_i(t)=\Omega t+\varphi_i(t)$ for a collective frequency $\Omega$ still to be determined,
\begin{equation}
\theta_j(t-\tau_{ij})-\theta_i(t)=\tilde\varphi_j-\varphi_i-k\,|\mathbf{x}_i-\mathbf{x}_j|,
\label{eq:lag}
\end{equation}
with $\tilde\varphi_j=\varphi_j(t-\tau_{ij})$ and the wavenumber $k\equiv\Omega/c$, since $\Omega\tau_{ij}=k|\mathbf{x}_i-\mathbf{x}_j|$.
In the rotating frame the equations of motion become
\begin{align}
m\ddot{\mathbf{x}}_i+\dot{\mathbf{x}}_i&=\frac1{N_i}\sum_{j\in\mathcal{N}_i}\tilde{\mathbf{e}}_{ij}\Bigl[1+J\cos(\tilde\varphi_j-\varphi_i-k d_{ij})-\frac1{\tilde d_{ij}}\Bigr],\nonumber\\
\mu\ddot\varphi_i+\dot\varphi_i&=\omega-\Omega+\frac K{N_i}\sum_{j\in\mathcal{N}_i}\frac{\sin(\tilde\varphi_j-\varphi_i-kd_{ij})}{\tilde d_{ij}},
\label{eq:rot}
\end{align}
with $d_{ij}=|\mathbf{x}_i-\mathbf{x}_j|$. This is an autonomous system in which the propagation delay has left behind a Sakaguchi-type phase lag~\cite{sakaguchi1986}, $\alpha_{ij}=kd_{ij}$. The lag is proportional to the distance between the partners, with the wavenumber $k=\Omega/c$ set by the collective frequency itself. Swarmalators with a constant phase lag have been studied in one~\cite{lizarraga2023} and two~\cite{senthamizhan2025} dimensions. Here the lag is neither constant nor imposed: it is generated by the signal propagation, it varies along the swarm, and it feeds back on the spatial structure through the factor $\cos(\tilde\varphi_j-\varphi_i-kd_{ij})$ in the attraction. Stationary configurations in the rotating frame are again equilibria with a static base, so Lemma~1 and Theorem~1 apply to Eqs.~\eqref{eq:rot}. The only difference is that the lag, which depends on the current partner positions, contributes instantaneous off-diagonal blocks $B_{ij}$ to Eq.~\eqref{eq:linear}. Note also that $\mathcal{J}_0$ now retains the lags $kd_{ij}$, so that steady boundaries in the rotating frame do depend on $c$, through the frustration $k$, but not on $m$ or $\mu$.

\subsection{Locked in-phase crystal}

We look for an in-phase locked crystal, $\varphi_i=$ const and $\mathbf{x}_i$ static, on a lattice in which every neighbour sits at the same distance $a$ (for $a<r<\sqrt3a$). Writing $u=ka=\Omega a/c$ for the phase lag across one bond, the phase equation gives
\begin{equation}
\Omega=\omega-\frac Ka\sin u,
\label{eq:Omega}
\end{equation}
and force balance on each bond, $1+J\cos u-1/a=0$, gives the lag-dependent lattice constant
\begin{equation}
a=\frac{1}{1+J\cos u}.
\label{eq:alag}
\end{equation}
Eliminating $\Omega$ and $a$, the bond lag solves the scalar self-consistency condition
\begin{equation}
c\,u\,(1+J\cos u)=\omega-K(1+J\cos u)\sin u .
\label{eq:selfc}
\end{equation}
For large $c$ the solution is close to $u=0$, $\Omega\simeq\omega$. As $c$ decreases, $u$ grows along a branch on which the collective frequency is pulled down from $\omega$ by the factor $\sin u$, and the lattice expands because $\cos u$ decreases. For small $c$, Eq.~\eqref{eq:selfc} has several solutions, which is the swarmalator counterpart of the delay-induced multistability of the Kuramoto model~\cite{yeung1999} and of the one-dimensional swarmalator model with a common frequency~\cite{okeeffe2026freq}.

\subsection{Stability}

With the positions frozen, linearizing Eq.~\eqref{eq:rot} about the locked crystal reproduces Eq.~\eqref{eq:phasesector} with the bond weights multiplied by $\cos u$:
\begin{equation}
\mu\,\delta\ddot\varphi_i+\delta\dot\varphi_i=K\cos u\sum_j\widetilde W_{ij}\bigl[\delta\varphi_j(t-\tau_{ij})-\delta\varphi_i(t)\bigr].
\end{equation}
For $\cos u>0$ this is the problem of Sec.~\ref{sec:sync} with $K\to K\cos u$. Theorem~2 then guarantees phase stability for all delays when $2\mu K\cos u\,D_i\le1$, and in particular for $\mu=0$. For $\cos u<0$ the effective coupling is repulsive and the in-phase crystal is unstable. The boundary $\cos u=0$ is a steady crossing, and by Theorem~1 its location does not depend on $m$ or $\mu$. On the lattice it is reached when $u=\pi/2$, where Eq.~\eqref{eq:alag} gives $a=1$ and Eq.~\eqref{eq:Omega} gives $\Omega=\omega-K$. The corresponding critical signal speed is
\begin{equation}
c^*=\frac{\Omega a}{u}=\frac{2(\omega-K)}{\pi},\qquad \omega>K .
\label{eq:cstar}
\end{equation}
Within this frozen-position criterion, when $\omega\le K$, the branch connected to $u=0$ approaches $\sin u\to\omega a/K$ as $c\to0$ without reaching $u=\pi/2$, and the in-phase crystal remains phase-stable for every signal speed. In this approximation a sufficiently fast common rotation is necessary for propagation delay to frustrate synchrony. The frozen-position criterion neglects the coupling between phase and position perturbations, which is nonzero when $\sin u\neq0$. We therefore test it against simulations of the full model.

\subsection{Simulations}

\begin{figure*}[t]
\includegraphics[width=0.92\textwidth]{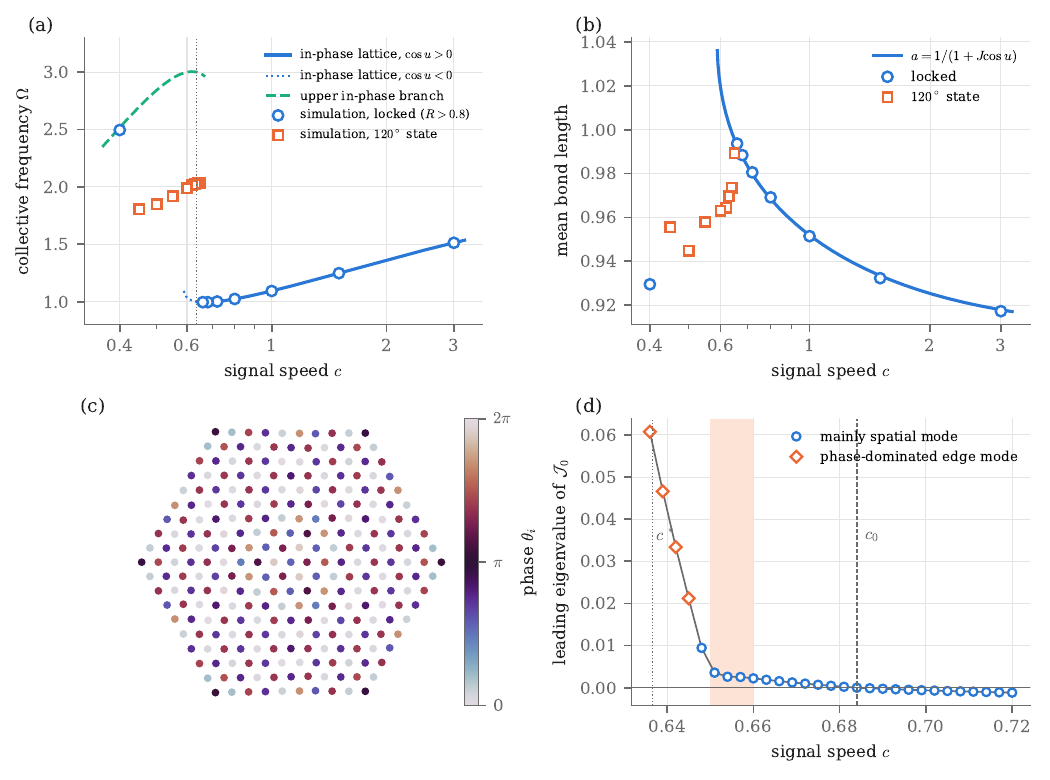}
\caption{Delay-induced frustration with a common frequency ($\omega=2$, $J=0.1$, $K=1$, $r=1.2$, $m=\mu=0$, hexagonal patch of $N=271$ sites). (a) Collective frequency versus signal speed. Lines: in-phase locked branches from Eqs.~\eqref{eq:Omega}--\eqref{eq:selfc}; the main branch is dotted where $\cos u<0$. Symbols: simulations, classified by the global order parameter. The dotted vertical line marks the frozen-position estimate $c^*=2/\pi$. (b) Mean bond length; the line is Eq.~\eqref{eq:alag} on the main branch. (c) Phases in the $120^\circ$ state at $c=0.6$. (d) Leading nonzero eigenvalue of the rotating-frame Jacobian $\mathcal{J}_0$ of the exact lattice, coloured by whether the eigenvector is mainly spatial or phase dominated. The steady boundary $c_0=0.684$ and the frozen-position estimate $c^*$ are indicated; the shaded band is the interval in which synchrony is lost in the simulations.}
\label{fig:freq}
\end{figure*}

To test these predictions on a configuration for which the locked in-phase lattice is an exact solution, we started from a hexagonal patch of $N=271$ sites with spacing $1/(1+J)$, with $J=0.1$, $K=1$, $\omega=2$, $r=1.2$ and $m=\mu=0$. Every bond is then force-free and every site has the same phase drive, $K\sin u/a$, independently of its coordination. We decreased $c$ in steps, integrating for $t=200$ at each value and continuing from the previous state. Figures~\ref{fig:freq}(a) and \ref{fig:freq}(b) compare the measured collective frequency and mean bond length with Eqs.~\eqref{eq:Omega}--\eqref{eq:selfc}. On the locked branch the agreement is at the level of $10^{-3}$: for $c=3$, $1.5$, $1$ and $0.8$ we measure $\Omega=1.5134$, $1.2486$, $1.0934$ and $1.0239$, against $1.5134$, $1.2488$, $1.0935$ and $1.0237$. The bond length grows from $0.9172$ to $0.9937$ between $c=3$ and $c=0.66$, against the predicted $0.9179$ and $0.9927$. The collective frequency is pulled down by the delay to half its natural value, and the crystal swells by $9\%$, purely because of the finite signal speed.

Phase coherence, measured by the order parameter $R=|\langle e^{i\theta_j}\rangle|$, is lost abruptly between $c=0.66$ ($R=0.9998$, and still $R=1.0000$ after a further $t=1500$) and $c=0.65$ ($R=0.03$). This is about $3\%$ above the frozen-position estimate $c^*=2/\pi\simeq0.637$ of Eq.~\eqref{eq:cstar}. To understand the discrepancy we applied Theorem~1 in the rotating frame. We computed the Jacobian $\mathcal{J}_0$ of Eqs.~\eqref{eq:rot} on the exact lattice, with the lags $kd_{ij}$ retained and the delays of the perturbations set to zero, as a function of $c$. Apart from four neutral modes (two translations, a rotation and the global phase), its leading eigenvalue crosses zero at $c_0=0.684$, where $\cos u=0.134$ [Fig.~\ref{fig:freq}(d)]. The critical eigenvector is extended (participation ratio $\approx160$ of $271$ sites) and carries only $8$--$24\%$ of its weight in the phases. It is a slow deformation of the lattice driven by the coupling between phases and positions that the frozen-position argument neglects. Equation~\eqref{eq:slowroot} turns the undelayed eigenvalue into the delayed growth rate. At $c=0.66$ it predicts $+2.01\times10^{-3}$, and at $c=0.70$ it predicts $-4.5\times10^{-4}$. Seeding the critical eigenvector with amplitude $10^{-3}$ in the full delayed simulation, we measured the growth rate of the lattice deformation (after removal of rigid translations and rotations) to be $+2.02\times10^{-3}$ and $-4.5\times10^{-4}$, respectively. At $c=0.66$ the deformation grows by a factor of $46$ over $t=2000$, while the phases remain locked. The steady boundary of the locked crystal is therefore $c_0=0.684$, as Theorem~1 requires. The visible loss of synchrony is a separate event: below $c\approx0.65$ a different set of modes, localized on the edge and dominated by the phases (phase share $0.6$--$0.8$, participation ratio $16$--$49$), acquire eigenvalues of order $10^{-2}$ [diamonds in Fig.~\ref{fig:freq}(d)], and these destroy the locked state within a few hundred time units.

Below the transition the patch settles into a state with $R\approx0.02$ in which the phase differences across bonds cluster around $|\Delta\varphi|=2\pi/3$ and $\langle\cos\Delta\varphi\rangle_{\rm bonds}\approx-0.46$ [Fig.~\ref{fig:freq}(c)]. This is the three-sublattice $120^\circ$ state familiar from frustrated antiferromagnets on the triangular lattice, now induced by the propagation delay. For an interior site of this state, three neighbours lead by $2\pi/3$ and three lag by $2\pi/3$, so the phase drive becomes $(K/6a)\sum_\pm3\sin(\pm2\pi/3-u)=(K/2a)\sin u$. Its collective frequency therefore obeys
\begin{equation}
\Omega_{120}=\omega+\frac{K}{2a}\sin\frac{\Omega_{120}\,a}{c},
\label{eq:Om120}
\end{equation}
with the opposite sign and half the magnitude of the in-phase shift~\eqref{eq:Omega}. With the measured bond lengths, Eq.~\eqref{eq:Om120} reproduces the simulated frequencies to within $0.4$--$1.0\%$ for $0.5\le c\le0.65$. The collective frequency thus jumps from $\Omega\simeq1.00$ to $\Omega\simeq2.04$ at the transition. At $c=0.4$ the swarm relocks in phase ($R=0.87$) on the upper branch of Eq.~\eqref{eq:selfc}, with $\Omega=2.496$ against the predicted $2.518$.

These results can be compared with those of Senthamizhan, Gopal and Chandrasekar~\cite{senthamizhan2025}, who added a constant Sakaguchi lag $\alpha_1=\alpha_2$ to both interaction functions of the all-to-all two-dimensional model. They worked mostly at $\alpha=1.568$, just below the value $\pi/2$ at which the frozen-position criterion of Sec.~\ref{sec:freq} places the loss of in-phase locking. They found static chimeras whose synchronized core rotates at a shifted frequency, active synchronized states that persist even for $K<0$, and global translational motion. The frequency shift is the constant-lag counterpart of Eq.~\eqref{eq:Omega}. Synchrony at negative $K$ cannot be explained by the phase sector alone, whose effective coupling $K\cos\alpha$ is then negative. Like the shift of our steady boundary from $c^*$ to $c_0$, it shows that the coupling between phases and positions matters for the stability of frustrated synchrony. The differences in our setting are that the lag is generated rather than imposed, that it grows with distance and is tied to the collective frequency through Eq.~\eqref{eq:selfc}, and that coupling is short-ranged. In our runs the frustrated lattice relaxed to the $120^\circ$ state, and we did not observe sustained translational motion. On the hexagonal patch the centroid stayed within $10^{-3}$ of its initial position for all $c\ge0.45$, and it drifted by $0.09$ only during the relocking transient at $c=0.4$.

Finally, we note that the single-shell lattice is not the generic outcome of relaxation from random initial conditions. When the same parameters are used with a crystal grown from a dense random cloud, the swarm settles into a glassy packing with about $13$ neighbours per site, on average, inside $r=1.2$. Force balance then holds only on average over the neighbourhood. The collective frequency still follows Eq.~\eqref{eq:Omega} at large $c$, where the lag is small and $\sin(kd)/d\simeq k$ is independent of distance. Synchrony, however, is lost already between $c=1$ and $c=0.8$, at which point the longest bonds, of length close to $r$, carry lags $kr\approx\pi/2$. In such packings the relevant frustration is set by the interaction range rather than by the mean spacing.

\section{Two dimensions: the async disk}
\label{sec:async2d}

For $K<0$ and $\omega_i=0$ the instantaneous model relaxes to static async: a disk-shaped swarm in which the phases are uniformly scrambled and the positions are frozen. This is the state that a repulsive phase coupling is meant to produce, and it is the state on which the delay acts most directly. In one dimension its delayed stability problem was solved exactly in Sec.~\ref{sec:1d}. In two dimensions it is not tractable in closed form even without delay, because the base state is a disordered configuration. We show here that its delay-induced instability nevertheless reduces, to leading order, to the scalar prototype of Sec.~\ref{sec:prototype}, and that the reduction can be made quantitative on the actual finite configuration.

\subsection{Cohesion at finite range}

A finite range constrains which disks exist at all. For $J=0.3$ and $N=1000$ we relaxed random initial conditions without delay for a sequence of ranges. With $K=-0.75$ the swarm keeps expanding for $r\le1.4$ over the times we simulated, whereas for $r=1.6$ it settles into a bound static async disk with radius of gyration $R_g=1.31$. In this disk every swarmalator interacts with about half of the population, so the range is genuinely finite but the disk is not a sparse network. For $r=1.8$ the disk contracts to $R_g=0.90$ and nearly every pair interacts. We therefore use $r=1.6$ throughout this section. The initial conditions matter as well. A dilute random start, with density well below that of the bound disk, lets every region of size $r$ contract around its own centre before it feels the rest of the population, and the swarm freezes into islands farther apart than $r$ that never merge again. We therefore start from a dense random square of side $(N/62.5)^{1/2}$, which expands into a single disk.

\subsection{Reduction to the scalar prototype}

Let $\{\mathbf{x}_i^*,\theta_i^*\}$ be a static async configuration. By Lemma~1 the delays are frozen at $\tau_{ij}=d_{ij}/c$ with $d_{ij}=|\mathbf{x}_i^*-\mathbf{x}_j^*|$, and the phase equation~\eqref{eq:th} linearizes to
\begin{align}
\mu\,\delta\ddot\theta_i+\delta\dot\theta_i={}&\frac K{N_i}\sum_{j\in\mathcal N_i}\frac{\cos\theta^*_{ji}}{d_{ij}}\bigl[\delta\theta_j(t-\tau_{ij})-\delta\theta_i\bigr]\nonumber\\
&-\frac K{N_i}\sum_{j\in\mathcal N_i}\frac{\sin\theta^*_{ji}}{d_{ij}^2}\,\mathbf e_{ij}\cdot\bigl[\delta\mathbf x_j(t-\tau_{ij})-\delta\mathbf x_i\bigr],
\label{eq:asynclin}
\end{align}
with $\theta^*_{ji}=\theta^*_j-\theta^*_i$ and $\mathbf e_{ij}$ the unit vector from $i$ to $j$. The perturbation that can grow coherently is a modulation of the local order parameter. We write $\delta\theta_i=\mathrm{Im}\bigl(\varepsilon_i\,e^{-i\theta_i^*}\bigr)e^{\lambda t}$ with a slowly varying complex amplitude $\varepsilon_i$, insert $\cos\theta^*_{ji}=\tfrac12\bigl(e^{i\theta^*_{ji}}+e^{-i\theta^*_{ji}}\bigr)$, and keep the terms that carry the factor $e^{-i\theta_i^*}$. The remaining terms carry phase factors such as $e^{i(\theta_i^*-2\theta_j^*)}$ and add up incoherently over the $N_i$ neighbours, and the diagonal sum $\sum_j\cos\theta^*_{ji}/d_{ij}$ vanishes on average for the same reason. The coherent part of the first line of Eq.~\eqref{eq:asynclin} is therefore
\begin{equation}
(\mu\lambda^2+\lambda)\,\varepsilon_i=\frac K2\sum_j\widetilde W_{ij}\,e^{-\lambda\tau_{ij}}\,\varepsilon_j,
\qquad \widetilde W_{ij}=\frac{1}{N_id_{ij}} .
\label{eq:asyncmode}
\end{equation}
The second line couples the phases to the positions, and the positions respond to the phases through the term $-J\sin\theta^*_{ji}(\delta\tilde\theta_j-\delta\theta_i)\,\mathbf e_{ij}/N_i$ of Eq.~\eqref{eq:x}. For a spatially uniform amplitude, $\varepsilon_i=\varepsilon$, both couplings involve the coherent sum $\sum_j\mathbf e_{ij}f(d_{ij})$ over an isotropic neighbourhood, which vanishes in the bulk of the disk. The uniform phase mode thus decouples from the positions, exactly as the phase sector of the synchronized crystal does (Sec.~\ref{sec:sync}). The same argument shows that it does not matter whether the delay acts on all coupling channels or on the phase coupling alone.

In the bulk of a disk of uniform density, a partner at distance $d$ has measure $2\pi d\,\mathrm dd$ and weight $1/d$, so the weight per unit distance is constant. With $N_i=\pi r^2\rho$,
\begin{equation}
\sum_j\widetilde W_{ij}\,e^{-\lambda d_{ij}/c}=\frac{2}{r^2}\int_0^r e^{-\lambda d/c}\,\mathrm dd=\frac2r\,\hat g(\lambda),
\end{equation}
where $\hat g$ is the Laplace transform of the uniform distribution on $[0,T]$, $T=r/c$. Equation~\eqref{eq:asyncmode} becomes the scalar prototype~\eqref{eq:scalar} with $m\to\mu$ and
\begin{equation}
a=\frac Kr .
\end{equation}
This is the same uniformly distributed delay that arises exactly in one dimension, here produced by the two-dimensional measure. Equations~\eqref{eq:phiH}--\eqref{eq:TH0} then give the critical signal speed $c_H=r/T_H$,
\begin{equation}
c_H=\frac{2|K|\sin^2(\varphi_H/2)}{\varphi_H^2},
\label{eq:cH2d}
\end{equation}
where $\varphi_H\in(0,\pi]$ is the root of
\begin{equation}
\varphi\cos\frac{\varphi}{2}=\frac{2\mu|K|}{r}\sin^3\frac{\varphi}{2},
\end{equation}
and in the overdamped limit
\begin{equation}
c_H=\frac{2|K|}{\pi^2}\qquad(\mu=0),
\label{eq:cH2d0}
\end{equation}
independently of the range. The range enters the coupling strength $a$ as $1/r$ and the maximal delay $T$ as $r$, and the two cancel. Three further consequences follow. First, only the phase inertia $\mu$ enters, not the spatial inertia $m$. Second, $\varphi_H$ decreases with $\mu$, and $c_H$ increases, so phase inertia destabilizes the async disk. Third, without delay the mode~\eqref{eq:asyncmode} is stable for $K<0$ at every wavelength. The Fourier transform of the kernel, $(2/r^2)\int_0^rJ_0(qd)\,\mathrm dd$, is positive for all $q$. This differs from the one-dimensional box kernel, whose negative lobes forced us to take $r=\pi$ in Sec.~\ref{sec:1d}.

For a uniform delay $\tau$ instead of a propagation delay, the same reduction gives $\mu\lambda^2+\lambda=\tfrac12K\sigma e^{-\lambda\tau}$. Here $\sigma$ is the Perron eigenvalue of $\widetilde W$, the coherent coupling of the uniform mode on the given disk. In the overdamped limit this is the Hayes problem, and Eq.~\eqref{eq:tauH_unif} gives
\begin{equation}
|K_c|\,\tau=\frac{\pi}{\sigma}.
\label{eq:Ktau}
\end{equation}
The async boundary in the $(\tau,K)$ plane is therefore a hyperbola. Its constant is fixed by the geometry of the disk alone.

\subsection{Finite disks}

Equation~\eqref{eq:cH2d} rests on two approximations: the bulk of a disk of uniform density, and the random-phase average that discards the incoherent terms. Both can be removed by solving the linearized phase sector~\eqref{eq:asynclin} on the actual configuration, with the actual phases $\theta_i^*$, finite range, $1/N_i$ normalization and delays $d_{ij}/c$, and with the positions held fixed. The characteristic matrix has the structure of Theorem~1, with the diagonal sum carrying no exponential. We followed its eigenvalue closest to zero, the collective mode, by Newton iteration on $\lambda$, using left and right eigenvectors for the derivative, and located the crossing of the imaginary axis in $c$. On the finite disk the collective mode is split into several nearly degenerate branches. Their growth rates differ by $10^{-3}$ to $10^{-2}$ near onset, so we took the crossing of the rightmost branch, obtained from several starting frequencies. This makes the crossing ill-conditioned at the level of a few percent.

\begin{figure*}[t]
\includegraphics[width=\textwidth]{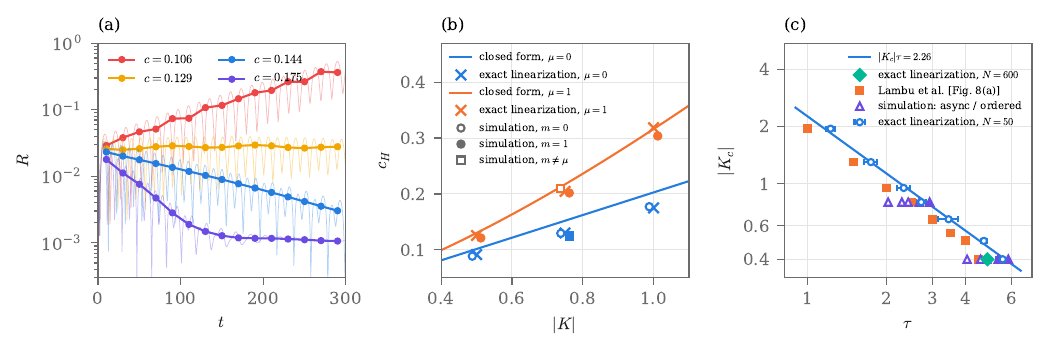}
\caption{Async disk in two dimensions. (a) Order parameter after a coherent phase kick ($N=1000$, $J=0.3$, $r=1.6$, $K=-0.75$, $m=\mu=0$) at four signal speeds. Thin lines: $R(t)$. Symbols: root-mean-square over windows of length $20$. The prediction of Eq.~\eqref{eq:cH2d} is $c_H=0.152$ and the exact linearization gives $0.130$. (b) Critical signal speed versus coupling. Lines: bulk formula~\eqref{eq:cH2d}. Crosses: exact linearization of the phase sector on the relaxed configuration. Symbols: kicked simulations, open for $m=0$, filled for $m=1$, squares for $m\neq\mu$ (colour gives $\mu$). (c) Async boundary of the uniformly delayed, phase-only model of Ref.~\cite{lambu2026} ($J=0.1$). Squares: values read from Fig.~8(a) of Ref.~\cite{lambu2026} ($N=50$). Circles: exact linearization ($N=50$, mean and standard deviation over four configurations); diamond: $N=600$, positions frozen and corrected as described in the text. Line: $|K_c|\tau=2.26$, Eq.~\eqref{eq:Ktau}. Triangles: direct simulations from four random initial conditions at $\tau/\tau_H=0.8$--$1.15$; open if all four remained async, filled if at least one ordered.}
\label{fig:async2d}
\end{figure*}

\subsection{Numerical test}

We relaxed the disk for $N=1000$, $J=0.3$, $r=1.6$ and $K=-0.5$, $-0.75$, $-1$ without delay ($T=400$). We then switched on the propagation delay and applied a coherent phase kick, $\theta_i\to\theta_i+0.05\sin(\theta_i-\psi)$, which raises $R$ to about $0.025$ above the async floor. The kick was followed for $t=300$ at six signal speeds bracketing the prediction~\eqref{eq:cH2d}, $c/c_H=0.70$--$1.30$, for $(m,\mu)=(0,0)$ and $(1,1)$. At $K=-0.75$ we added the swapped combinations $(1,0)$ and $(0,1)$. Because the kick excites the complex-conjugate pair of Hopf modes, $R(t)$ beats strongly [Fig.~\ref{fig:async2d}(a)]. We therefore measured growth rates from the root-mean-square of $R$ over windows of length $20$, until it reached either the noise floor or saturation, and interpolated the onset between the two signal speeds at which the rate changes sign.

The results are collected in Table~\ref{tab:async2d} and Fig.~\ref{fig:async2d}(b). The exact linearization of the finite disk reproduces the measured onsets to within $5\%$, about $3\%$ on average, in all eight cases. The bulk formula~\eqref{eq:cH2d} captures the dependence on $K$ and $\mu$ but is systematically high, by $12$--$15\%$ for $\mu=0$ and $3$--$8\%$ for $\mu=1$. Two effects contribute. The weights of a finite disk with a soft edge differ from those of the bulk, and in repulsive async, near neighbours tend to sit in opposite phase, which weakens the short-distance part of the coherent coupling. The phase-inertia prediction is borne out directly. At fixed $\mu$, changing $m$ from $0$ to $1$ moves $c_H$ by about $4\%$, whereas changing $\mu$ from $0$ to $1$ at fixed $m$ moves it by about $60\%$. The small residual effect of $m$ is the coupling to the positions neglected in Eq.~\eqref{eq:asyncmode}. It is of the same size as the change in the critical delay when positions are frozen in the uniform-delay calculation below. Below onset the disk keeps its size, $R_g=1.30$--$1.31$ in every stable run. The swarm swells only after the phase instability has saturated, so there is no separate spatial instability at these parameters.

\begin{table}[t]
\caption{Onset of the delay-induced instability of the two-dimensional async disk ($N=1000$, $J=0.3$, $r=1.6$): critical signal speed from kicked simulations, from the exact linearization of the phase sector on the relaxed configuration (positions held fixed, hence independent of $m$), and from the bulk formula~\eqref{eq:cH2d}.}
\label{tab:async2d}
\begin{ruledtabular}
\begin{tabular}{ccccc}
$K$ & $(m,\mu)$ & simulation & exact linearization & Eq.~\eqref{eq:cH2d}\\
\hline
$-0.5$ & $(0,0)$ & $0.089$ & $0.092$ & $0.101$\\
$-0.5$ & $(1,1)$ & $0.121$ & $0.126$ & $0.130$\\
$-0.75$ & $(0,0)$ & $0.130$ & $0.130$ & $0.152$\\
$-0.75$ & $(1,0)$ & $0.125$ & $0.130$ & $0.152$\\
$-0.75$ & $(0,1)$ & $0.210$ & $0.205$ & $0.217$\\
$-0.75$ & $(1,1)$ & $0.202$ & $0.205$ & $0.217$\\
$-1$ & $(0,0)$ & $0.177$ & $0.175$ & $0.203$\\
$-1$ & $(1,1)$ & $0.304$ & $0.319$ & $0.316$\\
\end{tabular}
\end{ruledtabular}
\end{table}

\subsection{Uniform phase-only delay}

Equation~\eqref{eq:Ktau} applies directly to the model of Lambu \emph{et al.}~\cite{lambu2026}, the OHS model with all-to-all coupling and a uniform delay in the phase coupling only. For $J=0.1$ and $N=50$ they observed that async is destroyed, through an explosive transition to synchronized ring and boiling states, along a boundary that they fitted with the power law $K_c\propto\tau^{-1.02}$. Their Fig.~8(a), which is consistent with the $J=0.1$ curves of their Figs.~6 and~7, gives $|K_c|\tau\simeq1.93$ (range $1.80$--$2.00$) for $1\le\tau\le4.5$. Equation~\eqref{eq:Ktau} predicts an exact hyperbola, i.e.\ an exponent of $-1$. To obtain its constant without the random-phase approximation, we relaxed async disks of their model for seven values of $K$ between $-0.4$ and $-1.95$, with four independent configurations each. We computed the rightmost oscillatory root of the full linearization, positions included, by pseudospectral collocation~\cite{michiels2007}, and located its crossing by bisection in $\tau$. The result is $|K|\tau_H=2.26\pm0.15$ for $N=50$, with a fitted exponent of $-1.007$ [Fig.~\ref{fig:async2d}(c)]. Freezing the positions raises the critical delay by only $2$--$5\%$, confirming that the mode is a phase mode. For $N=600$ the full linearization is too large for this method; with the positions frozen we obtain $|K|\tau_H=1.99$, and correcting by the $2$--$5\%$ effect of the positions found at $N=50$ gives $|K|\tau_H\approx1.93$. Direct simulations of the same model confirm the linear threshold: a kicked async disk decays at $0.95\,\tau_H$ and grows at $1.05\,\tau_H$, both at $K=-0.8$ and at $K=-0.4$. From random initial conditions, the protocol of Ref.~\cite{lambu2026}, async persisted in all our runs ($t\le600$, four initial conditions per point) up to $|K|\tau\approx1.9$--$2.1$, and ordered states appeared from $|K|\tau\approx2.1$--$2.3$. The theory thus explains the observed power law as a Hayes boundary of the uniform phase mode and reproduces its constant to within about $15\%$ at $N=50$. The remaining difference is between our simulations of the stated model and the published values, not between theory and model. Coarse sampling in $K$, unspecified pre-histories, much longer runs and finite-size scatter (about $\pm7\%$ between configurations at $N=50$) are all plausible sources.

\subsection{Beyond onset}

\begin{figure}[t]
\includegraphics[width=\columnwidth]{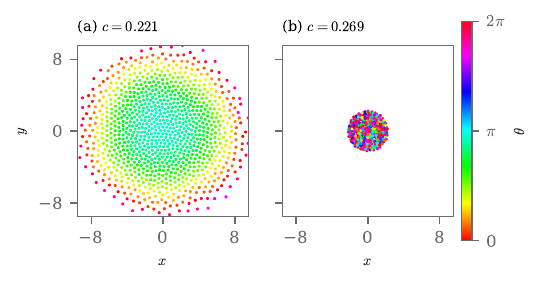}
\caption{States beyond the async instability ($N=1000$, $J=0.3$, $r=1.6$, $K=-1$, $m=\mu=1$, $c_H=0.30$), at $t=1500$ after a kick of the async disk, colour-coded by phase and drawn on the same scale. (a) Well below onset: a rotating target wave with $\Omega=0.517$ and outward-running phase. (b) Close to onset: the disk keeps its size and stays weakly ordered, without collective rotation.}
\label{fig:endstate}
\end{figure}

To follow the instability past saturation, we continued kicked runs below onset to $t=1500$. We used $c/c_H\approx0.73$--$0.92$, with $(m,\mu)=(0,0)$ and $(1,1)$ for each $K$ (eight runs). For $K=-0.75$ and $K=-1$ and $c/c_H\approx0.73$--$0.82$, all four runs end in the same kind of state, a rotating target wave [Fig.~\ref{fig:endstate}(a)]. Every swarmalator turns at a common frequency $\Omega$, although every natural frequency is zero, and the sign of $\Omega$ is selected spontaneously. The frequency spread across the swarm is below $0.04$. The phase is nearly uniform locally, with a mean local order parameter of $0.92$--$0.94$ within the range $r$, but it varies smoothly with the distance $\rho$ from the centre, $\theta\simeq\Omega t+k_\rho\rho$. The radial order parameter $Q=\max_{k_\rho}|\langle e^{i(\theta_j-k_\rho\rho_j)}\rangle|$ is $0.95$--$0.97$, and $|k_\rho|\simeq0.4$ with $k_\rho\Omega<0$, so the waves run outward. Meanwhile the swarm swells from $R_g=1.3$ to $R_g\approx6$--$7.5$, and each swarmalator keeps only $20$--$32$ partners within its range. In all four runs $R_g$ is still growing at $t=1500$, in one of them only slowly, so the final size is not settled. This state is the propagation-delay counterpart of the rotating synchronized state found with uniform phase-only delay~\cite{blum2022}. We do not observe the concentric rings with a phase jump of $2\pi$ between them reported in Ref.~\cite{lambu2026}. The target wave is a single smooth twist, and its wavenumber is not set by the propagation, since $\Omega/c\approx2.3$--$2.5$ is about six times larger than $|k_\rho|$.

The frequency follows from the rotating-frame equations of Sec.~\ref{sec:freq}. For a uniformly rotating phase, Eq.~\eqref{eq:rot} with $\omega=0$ and $\varphi_i=\mathrm{const}$ requires
\begin{equation}
\Omega=-\frac K{N_i}\sum_{j\in\mathcal N_i}\frac{\sin(\Omega d_{ij}/c)}{d_{ij}}
\label{eq:rotsync}
\end{equation}
on average over the swarm. The radial twist enters the neighbour average only at second order, because its contribution is odd under reflection through each swarmalator. Evaluated on the final configurations, Eq.~\eqref{eq:rotsync} has a single root in each of the four runs: $\Omega=0.265$, $0.361$, $0.352$ and $0.516$, against the measured $0.268$, $0.360$, $0.355$ and $0.517$. The agreement is within $1\%$. For $K<0$ the right-hand side is positive only because the delay shifts the phase of the received signal. A repulsive coupling is thus converted into an effective attraction at a self-selected frequency, as in the delayed Kuramoto model~\cite{yeung1999}.

Two other outcomes occur. For the weaker coupling $K=-0.5$ the target wave forms as well, but the dilute swarm sheds swarmalators at its edge, and by $t=1500$ the frequency locking has degraded (spread $0.05$--$0.13$). Its frequency then deviates from Eq.~\eqref{eq:rotsync} by $9$--$20\%$. Closer to onset, at $c\approx0.9\,c_H$ with $\mu=1$ for $K=-0.75$ and $-1$, no rotation develops [Fig.~\ref{fig:endstate}(b)]. The disk keeps its size, $R_g=1.30$, and the order parameter fluctuates irregularly between $0.1$ and $0.3$ with zero mean frequency. Whether the target wave and this weakly ordered disk coexist near onset, and how the target wave selects its wavenumber, we leave open.

\section{Discussion}
\label{sec:discussion}

Propagation delay changes the logic of delayed swarmalator models: the delay stops being a parameter and becomes a property of the configuration. With finite-range coupling every delay is bounded by the transit time $T=r/c$, and the distribution of delays is inherited from the distribution of distances. This single fact accounts for most of our results. In the one-dimensional async state the distances are uniform, so the problem reduces exactly to a delay distributed on $[0,T]$. In the two-dimensional async disk the density of partners grows as $d$ while the coupling decays as $1/d$, so the uniform distribution reappears and the threshold $c_H=2|K|/\pi^2$ loses its dependence on the range. In a crystal the distribution is sharply peaked at $a/c$, which is why lattice-mode formulas with a single delay work so well. The state dependence of the delay, which makes the nonlinear problem technically demanding~\cite{hartung2006}, is invisible at linear order around stationary states (Lemma~1). Theorem~1 then confines the effect of delay and inertia to Hopf boundaries and to the rates of the slow dynamics near steady boundaries, which do not move. Both effects appeared in our tests: the uniformly delayed async state is destroyed by a Hopf boundary invisible to a steady analysis, and the frequency-frustrated crystal reaches its unchanged steady boundary through a slow mode whose delayed rate Eq.~\eqref{eq:slowroot} predicts.

Delay and inertia are most closely linked in the synchronized crystal. Without phase inertia, the phase sector of the crystal is stable for every configuration of delays. With it, this robustness survives exactly up to $2\mu KD_i=1$. As a sufficient condition this bound is known for damped consensus networks~\cite{munz2008}. Here it acquires a physical meaning: it is the appearance of a resonance peak in the response of the local phase mode, at a damping ratio of $1/\sqrt2$, not the onset of underdamping. The delayed network signal can destabilize only a mode that amplifies periodic forcing. This complements the observation of Smirnov \emph{et al.}~\cite{smirnov2025} that weak delay generates effective inertia: once inertia is present, delay feeds an existing resonance instead of creating a new one. Because swarmalator crystals grown from random initial conditions are polycrystalline, and grain boundaries and edges shift the resonance in both directions, the spectrum of the actual contact network, not that of an idealized lattice, is the correct input for such predictions.

The common-frequency case shows that delay can generate frustration on its own. In a rotating population a propagation delay is equivalent to a Sakaguchi phase lag proportional to distance, with a wavenumber $k=\Omega/c$ set self-consistently by the collective frequency. Swarmalators with an imposed constant lag have been studied before~\cite{lizarraga2023,senthamizhan2025}. Here no lag is imposed: it emerges from the finite signal speed, couples back to the geometry through the attraction, and eventually turns the in-phase crystal into a $120^\circ$ state. The same emergent lag selects the frequency of the rotating target wave that a repulsive phase coupling produces beyond the async instability.

Several limitations should be stated. We analysed the phase sector of the two-dimensional crystal rigorously, but not the delayed spatial sector. Its coupling blocks are $2\times2$ matrices, and the maximum-modulus argument of Theorem~2 does not carry over directly. The breathing and boiling states found with phase-only delay~\cite{blum2022,blum2025aging} presumably involve that sector. In one dimension we did not treat the phase wave, whose delay-induced Hopf bifurcation was analysed for uniform delay in Ref.~\cite{okeeffe2026delay}, and we restricted the async analysis to $r=\pi$, because for $r<\pi$ the box-shaped kernel destabilizes the symmetric async state without delay. For the two-dimensional async disk we treated only the uniform phase mode. Its decoupling from the positions holds in the bulk, and the residual coupling appears as a $4\%$ dependence of the onset on $m$. The bulk formula~\eqref{eq:cH2d} overestimates the threshold by up to $15\%$, and only the linearization on the actual configuration removes this offset. Our simulations, with up to a thousand swarmalators, resolve linear growth rates but do not map systematically the nonlinear states that follow the instabilities. Finally, the quasi-static delay~\eqref{eq:qs} is exact for the linear analyses but carries relative errors of order $V/c$ in moving states.

Natural extensions include a classification of the post-instability states and of how the target wave selects its wavenumber, the delayed spatial sector of the crystal, and heterogeneous natural frequencies, for which the lag $\Omega_id_{ij}/c$ becomes site dependent. Robotic swarms that exchange phase information by radio or acoustic signals would offer direct control over the ratio of transit time to actuation time, the quantity our results identify as decisive.

\section*{Data availability}
The simulation codes (Python and Fortran~90), the analysis scripts and the data underlying the figures and Table~\ref{tab:async2d} are available at [https://github.com/anirbanray85/Propagation-delay-in-inertial-swarmalators-with-finite-range-coupling.git].

\begin{acknowledgments}
The authors gratefully acknowledge Gour Mahavidyalaya, Mangalbari, Malda, West Bengal, for providing the necessary computing and laboratory infrastructure to carry out this research work. The authors also thank the One Nation One Subscription (ONOS) initiative of the Government of India, coordinated by INFLIBNET, for providing access to scholarly e-resources and journals that facilitated this study.
\end{acknowledgments}

\appendix
\section{Delay kernels of the ring model}
\label{app:kernels}

We evaluate $I_k(s)=\int_0^r\cos(ku)\,e^{-su}\,du$ for complex $s$ and integer $k\ge0$. Writing $\cos ku=\tfrac12(e^{iku}+e^{-iku})$,
\begin{align}
I_k(s)&=\frac12\sum_{\pm}\int_0^re^{(\pm ik-s)u}du\nonumber\\&=\frac12\sum_\pm\frac{e^{(\pm ik-s)r}-1}{\pm ik-s}\nonumber\\
&=\frac12\left[\frac{1-e^{(ik-s)r}}{s-ik}+\frac{1-e^{-(ik+s)r}}{s+ik}\right].
\end{align}
Bringing both terms to the common denominator $s^2+k^2$,
\begin{align}
I_k(s)&=\frac{1}{2(s^2+k^2)}\Bigl[(s+ik)\bigl(1-e^{-sr}e^{ikr}\bigr)\nonumber\\&\qquad\qquad+(s-ik)\bigl(1-e^{-sr}e^{-ikr}\bigr)\Bigr]\nonumber\\
&=\frac{1}{s^2+k^2}\Bigl[s-e^{-sr}\bigl(s\cos kr-k\sin kr\bigr)\Bigr],
\end{align}
which is Eq.~\eqref{eq:Ik}. For $k=0$ the integral is elementary, $I_0=(1-e^{-sr})/s$, and the general formula reproduces it. The limit $s\to0$ gives $I_k(0)=\sin(kr)/k$ and $I_0(0)=r$. The trigonometric identities quoted before Eq.~\eqref{eq:CpSp} then yield $C_p$ and $S_p$. For $r=\pi$ and $p=1$,
\begin{align}
C_1+S_1&=\frac{1-e^{-\pi s}}{\pi s},\nonumber\\ C_1-S_1&=\frac{I_2(s)}{\pi}=\frac{s\,(1-e^{-\pi s})}{\pi(s^2+4)},
\end{align}
so $C_1=S_1=1/2$ at $s=0$, $C_1-S_1=O(s^2)$, and the neutral root $\lambda=0$ of the second factor in Eq.~\eqref{eq:factor} is simple. All closed forms were checked against adaptive quadrature at complex $s$ to machine precision.

The uniform-delay limit of Sec.~\ref{sec:1d_uniform} is obtained by replacing $e^{-s|u|}$ in Eqs.~\eqref{eq:Cp}--\eqref{eq:Sp} by the constant $e^{-\lambda\tau}$, which gives $C_p=C_p(0)e^{-\lambda\tau}$ and $S_p=S_p(0)e^{-\lambda\tau}$. With $r=\pi$, $C_1(0)=S_1(0)=\tfrac12$, and Eq.~\eqref{eq:Deltap} becomes
\begin{align}
&\Bigl(P_m-\tfrac J4E\Bigr)\Bigl(P_\mu-\tfrac K4E\Bigr)-\tfrac{JK}{16}E^2\nonumber\\
&\qquad=P_mP_\mu-\tfrac E4\bigl(KP_m+JP_\mu\bigr),
\end{align}
with $E=e^{-\lambda\tau}$,
which is Eq.~\eqref{eq:unif1d}.

\section{Numerical methods}
\label{app:numerics}

\emph{Direct simulations.} Equations~\eqref{eq:x}--\eqref{eq:th} and \eqref{eq:1dx}--\eqref{eq:1dth} were integrated with a fixed step $\Delta t$. Inertial coordinates use a semi-implicit Euler scheme, $v\leftarrow v+\Delta t\,(F-v)/m$ followed by $x\leftarrow x+\Delta t\,v$, and overdamped coordinates an explicit Euler step. The positions and phases of all swarmalators are stored at every step in a circular history buffer of length $\lceil T/\Delta t\rceil+4$, where $T=r/c$ is the maximal delay permitted by the finite range. At each step and for each ordered pair within range, the delay $\tau_{ij}=d_{ij}/c$ is recomputed from the current configuration, Eq.~\eqref{eq:qs}, and the emitter's retarded position and phase are obtained by linear interpolation between the two stored time levels that bracket $t-\tau_{ij}$. The initial history is the initial configuration, held static for positions and continued backwards at constant angular velocity for phases, which is exact for stationary and uniformly rotating states. Pair sums are evaluated directly, at a cost of $O(N^2)$ per step, using compiled code. We used $\Delta t=0.05$ for the ring model and $\Delta t=0.01$ in two dimensions. The simulations of the async disk (Sec.~\ref{sec:async2d}) used a separate Fortran~90 code with cell lists, parallelized with OpenMP, and a second-order Heun scheme with $\Delta t=0.01$. Its history buffer stores positions, phases and their cosines and sines, and retarded values are again obtained by linear interpolation; for lags shorter than $\Delta t$ the interpolation uses the predictor state. This code and the Python version used elsewhere agree to $5\times10^{-13}$ from identical initial conditions, and they reproduce the locked-lattice frequencies of Sec.~\ref{sec:freq} to four digits. Halving the step changed the measured growth rate of the ring model at $c=0.271$ from $0.0144$ to $0.0137$, which is within the scatter between realizations, and that of the linearized crystal at $\mu=1$, $c=0.18$ by less than $1\%$.

\emph{Growth rates.} In the uniformly delayed ring model the sums reduce to the delayed order parameters $Z_\pm$, and we fitted $\ln S_+$ for $t>20$ up to the first time at which $S_+$ exceeded $0.08$. For the ring model with propagation delay we fitted $\ln S$, $S=(S_+^2+S_-^2)^{1/2}$, for $t>10$ up to the first time at which $S$ exceeded $0.25$. Fits spanning less than $20$ time units were discarded; this removed one point (at $c=0.15$, $m=0$). In two dimensions the observable is the root-mean-square phase velocity $\langle\dot\theta_i^2\rangle^{1/2}$, which is insensitive to the neutral global phase shift.

\emph{Async disk.} Undelayed disks were relaxed for $t=400$ from a dense random square; the delay was then switched on and the phases kicked, $\theta_i\to\theta_i+0.05\sin(\theta_i-\psi)$, with $\psi$ random. Because the kick excites both members of the conjugate Hopf pair, $R(t)$ beats; growth rates were therefore fitted to the logarithm of the root-mean-square of $R$ over consecutive windows of length $20$, from $t=10$ until the window value left the interval $(3\times10^{-3},0.3)$. The exact linearization of the phase sector on the relaxed configuration used a nonlinear-eigenvalue Newton iteration on the eigenvalue of the characteristic matrix closest to zero, with left and right eigenvectors for the derivative, started from several frequencies; the onset is the crossing of the rightmost branch. For the uniformly delayed model of Ref.~\cite{lambu2026}, async equilibria were obtained from undelayed runs to $t=2000$, the Jacobians were evaluated analytically and checked against finite differences (maximum error $8\times10^{-11}$), and the rightmost oscillatory root was computed by pseudospectral collocation of the delay equation on eight Chebyshev nodes, which changes it by less than $10^{-6}$ compared with twelve and sixteen nodes, followed by bisection in $\tau$. Slow real eigenvalues of order $10^{-3}$, which reflect the residual creep of these finite-$N$ async states, were excluded.

\emph{Linearized delay equations on the crystal.} Critical signal speeds of the synchronized crystal (Sec.~\ref{sec:sync}) were obtained by integrating the linear phase-sector equations~\eqref{eq:phasesector}, with the exact bond weights and delays of the relaxed crystal, from random initial data of amplitude $10^{-6}$ for $t=1500$. We fitted the logarithm of the root-mean-square phase velocity over the second half of the run. An instability was declared when the rate exceeded $10^{-3}$. For each $\mu$ the signal speed was scanned on a logarithmic grid from $c=1$ down to $c=0.02$, and the first sign change was refined by seven bisection steps. Near the bound, where rates are of order $10^{-3}$, we used runs of length $t=5000$.

\emph{Characteristic roots of the ring model.} Roots of Eq.~\eqref{eq:Deltap} were located by Newton iteration from a dense grid of initial points. The number of roots in the right half-plane was counted independently with the argument principle along the boundary of the rectangle $[\delta,40]\times[-40,40]$, discretized with $8\times10^5$ points. Because every mode has an exact neutral root at $\lambda=0$ when $r=\pi$, we used $\delta=10^{-3}$--$10^{-2}$. Contours passing within $10^{-4}$ of that root produced spurious phase jumps, which we identified by locating the roots directly in 30-digit arithmetic. Hopf thresholds were obtained by solving ${\rm Re}\,\Delta_p(i\Omega)={\rm Im}\,\Delta_p(i\Omega)=0$ for $(\Omega,c)$ and compared with the closed forms of Sec.~\ref{sec:prototype}.

\emph{Rotating-frame Jacobians.} For Sec.~\ref{sec:freq} we built the exact locked lattice for each $c$ from Eqs.~\eqref{eq:Omega}--\eqref{eq:selfc}, confirmed that the residual of Eqs.~\eqref{eq:rot} was below $10^{-13}$, and computed the Jacobian by central differences with step $10^{-6}$. The derivatives with respect to the retarded partner coordinates ($A_{ij}$) and the current coordinates ($B_{ij}$) were taken separately, which gives both $\mathcal{J}_0$ and $\Delta'(0)$ in Eq.~\eqref{eq:slowroot}. In the seeded simulations, the deformation was measured as the root-mean-square displacement from the base lattice after an optimal rigid translation and rotation (orthogonal Procrustes alignment).

\bibliography{refs}

\end{document}